\documentclass{article}

\usepackage{arxiv}

\usepackage[utf8]{inputenc}
\usepackage[T1]{fontenc}
\usepackage{hyperref}
\usepackage{url}
\usepackage{booktabs}
\usepackage{amsfonts}
\usepackage{nicefrac}
\usepackage{microtype}
\usepackage{graphicx}
\usepackage{amsmath,amssymb}
\usepackage{bm}
\usepackage{amsthm}
\usepackage{multirow}
\usepackage{float}
\usepackage{xcolor}
\usepackage{array}

\newtheorem{theorem}{Theorem}
\newtheorem{proposition}{Proposition}
\newtheorem{corollary}{Corollary}

\newcommand{\dd}{\mathrm{d}}
\newcommand{\Asq}{\tilde A_{ij}\tilde A^{ij}}
\newcommand{\Nc}{\mathcal{N}}
\newcommand{\MADM}{M_{\mathrm{ADM}}}
\newcommand{\Mirr}{M_{\mathrm{irr}}}

\newcommand{\psiN}{\psi_{N}}
\newcommand{\erf}{\operatorname{erf}}
\graphicspath{{figures/}}

\title{Einstein-Net: Error-Bounded Initial Data for Binary Black Holes}

\author{
  Hassan Ugail \\
  Centre for Visual Computing and Intelligent Systems \\
  University of Bradford \\
  United Kingdom \\
   \\
}

\begin{document}
\maketitle

\begin{abstract}
The generation of numerical simulations of two merging black holes requires one to start with some initial data, which must be solutions to the constraint equations of general relativity. While the fast generators of such data report only a residual, a small residual does not provide information about the distance of the data to the exact solution. We derive explicit bounds that map the Hamiltonian residual of an approximate puncture solution to limits on its error in the conformal factor, mass, and gradient, the last of which reaches quantities measured on a horizon surface. To carry these bounds, we introduce Einstein-Net, a neural network in which only the Hamiltonian constraint can be violated. We use our approach to study the case of two black holes aligned on a common axis but with arbitrary mass ratios, momenta, and aligned spins. In fifteen hundred independent test configurations, our evaluated bounds were always above the actual error. Furthermore, when applied to a classical spectral solver, our bounds tracked its error through ten orders of magnitude.
\end{abstract}


\section{Introduction}

Assuming we have defined the geometric configuration of a spacelike hypersurface that represents an instantaneous slice of the spacetime manifold, this piece of data is often referred to as the ``initial data'' or simply ``data'', which is then utilised as an input for numerical simulations of the black hole binary system. This initial data, which is essentially the geometry of the hypersurface, allows researchers to parameterise the initial conditions of the system and subsequently compute the time evolution of the spacetime. In addition to the above, there are some conditions that need to be satisfied when selecting a geometry. In other words, the selection of a geometric configuration is constrained by some hard limits. This means that the choice of geometry is not entirely arbitrary. There are some conditions that must be met before a particular geometry can be adopted. Four of the ten Einstein's field equations are those without time derivatives, which are used to impose constraints on the initial conditions. This results in a nonlinear elliptic problem \cite{adm,york1971,york1972,cook2000}, which is then used to formulate the initial data. For black holes, the standard construction combines the conformal decomposition of York with the closed-form extrinsic curvature of Bowen and York \cite{bowenyork} and the puncture representation of Brandt and Br\"ugmann \cite{brandt}, in which the singular part of the conformal factor is written down explicitly, and only a regular correction remains to be solved for. This is the starting point of the moving-puncture simulations \cite{campanelli2006,baker2006}, and the single-domain spectral method of Ansorg, Br\"ugmann and Tichy \cite{ansorg} has been the workhorse for producing such data for two decades.

The problem here is the enormous volume of data. The formation of a diverse waveform catalogue for the current and coming gravitational-wave detectors requires the generation of data for many thousands of configurations. This data depends on various parameters, which include masses, momenta and spins. As a result, for every new choice of parameters, there will be a new elliptic system to solve. This task is computationally extensive and repeated many times over. This leads one to wonder if it is possible to generate a whole family of configurations at the same time. If such a generator can be built, this will certainly avoid the need for a separate solver for each configuration. 

A neural network architecture that incorporates physics-based constraints, such as in \cite{raissi,karniadakis}, is one way to work around this challenge. Such networks take physical parameters as additional inputs. In \cite{zhou2026}, Zhou et al.\ have undertaken important work on solving the Hamiltonian constraint for binary black hole problems. Their method is a computational network that solves this problem for individual binary cases, where each case is modelled by a different network. They report relative errors between one and nine per cent compared to spectral solver solutions. De Ceuster and Li \cite{deceuster2026} took a different route and wrapped a differentiable spectral solver in a sparse-grid interpolant over the binary parameters, which returns data whose discrete residual is below $10^{-10}$ together with derivatives with respect to the parameters.

What the parametric generators deliver to the user is a residual, i.e., a measure of how well the generated result satisfies the governing equation, rather than an indication of the difference between the result and the exact solution. This is an important distinction because a model with a smaller residual could still have a larger mass error, e.g., \cite{ugail2026einstein}. De Ceuster and Li note that for their specific framework, the residual and field error are almost independent quantities. This is especially important in numerical relativity, where the initial data affects the subsequent accuracy of the results. Similarly, in our previous work on Weyl diagnostics in inhomogeneous cosmologies, we addressed the question of trustworthy numerical diagnostics in relativistic contexts \cite{ugail2026weyl}.

The question of whether a given residual can be associated with an error is certainly not new. The a posteriori error analysis of the Einstein constraints is well known in the finite element literature, and there has been much work on this topic. For example, Aksoylu et al.\ \cite{aksoylu2008} have derived residual based estimates for Galerkin approximations of the constraint equations on general domains, which are then used to inform adaptive mesh refinement strategies.  Such estimates are expressed in terms of the energy type norms, which are based on the Galerkin solutions on the discrete mesh. The main purpose of these estimates is to guide the judgement on where the mesh should be refined. What we offer here is a different, more specific category of result. We prove pointwise bounds with explicit numerical constants on the error of the approximate solution to the asymptotically flat puncture problem, depending only on the residual of the given approximate solution, but not on the specific numerical method used to compute it. These bounds control the conformal factor at every point, the ADM mass, and the gradient, and through the gradient, the expansion and area of a surface. Despite the work that has been done in this area, to our knowledge, explicit bounds of this form have not been available for the puncture data, and the two generators discussed above do not provide such bounds.

Our approach has two parts. Firstly, we consider the set of bounds. The derivation of bounds for the conformal factor and the Arnowitt--Deser--Misner (ADM) mass is based on applying the comparison principle for elliptic operators \cite{gilbarg}. This result holds for any superposition of Bowen--York punctures, and we formally define the class of approximate solutions to which this claim extends. We also prove that this theorem does not require a positivity condition. With the introduction of a second bound, the gradient of the error can then be controlled, and so can the quantities evaluated on a horizon surface. The second part is a network that carries these bounds, whose output is assembled so that as many physical requirements as possible hold independently of the training, following the idea of hard constraints in neural trial functions \cite{lagaris,lu2021}. The Bowen--York superposition solves the momentum constraint. Both the puncture singularities, the positivity of the conformal factor, the asymptotic behaviour and the exact two-hole solution at rest are all part of the output formula. An exact rescaling of the constraint allows a single small network of shared weights to describe both holes' neighbourhoods.

Here we consider the problem of two punctures placed on the same axis but otherwise free, where we assume the momenta and spins are aligned with the axis. The mass ratio, separation between the punctures, momentum and both spins are varied independently. The head-on configuration is noteworthy for its axisymmetric nature, which allows a highly accurate reference solution to be computed at a relatively low cost. The bounds hold for any superposition of Bowen--York tensors and therefore apply to orbiting configurations as well, although the network for those is left for subsequent work. The major conclusions of this work are as follows. Across $1\,500$ independent test configurations, the evaluated bounds on the field, on the mass and on the gradient were above the true error in every single case. The above analysis is extended to the results produced by a classical spectral solver. The derived bounds closely followed the convergence curve produced by the solver from $10^{-2}$ to $10^{-12}$. The bounds are the intrinsic bounds of the two-puncture problem, and the network solver is just one of several computational tools that can carry such bounds.

This paper is structured as follows. First, we define the constraint problem for two punctures in Section~\ref{sec:problem}. Then, we describe the network in Section~\ref{sec:net} and the training procedure. In Section~\ref{sec:cert}, we derive the error bounds and form a statistical acceptance criterion. We present our experiments and results in Section~\ref{sec:results}, and finally, we close with a discussion in Section~\ref{sec:conc}. Proofs and numerical details are left for the appendices.

\section{The constraint equations for two black holes}
\label{sec:problem}

We use geometrised units, $G=c=1$, and follow the conventions of \cite{baumgarte,alcubierre}. The intrinsic spatial geometry of a slice of a given spacetime can be fully captured by the metric tensor $\gamma_{ij}$, which encodes the fundamental properties of the spatial geometry. The slice is also described by the extrinsic curvature tensor $K_{ij}$, which describes how the spatial geometry is embedded in the larger spacetime. With the conformal decomposition $\gamma_{ij}=\psi^4\tilde\gamma_{ij}$ and $K_{ij}=\psi^{-2}\tilde A_{ij}+\frac13\gamma_{ij}K$, a conformally flat background $\tilde\gamma_{ij}=\delta_{ij}$ and maximal slicing $K=0$, the vacuum constraints reduce to,

\begin{equation}
\partial_j\tilde A^{ij}=0,\qquad \Delta\psi+\tfrac18\,\Asq\,\psi^{-7}=0.
\label{eq:constraints}
\end{equation}

The flat Laplacian is denoted by $\Delta$. The momentum constraint is linear and can be solved analytically. For problems with two punctures at $x_1$ and $x_2$, the solution for the momentum constraint is given by the algebraic sum of two distinct Bowen--York tensors \cite{bowenyork},

\begin{equation}
\tilde A^{ij}=\sum_{a=1}^{2}\left\{\frac{3}{2r_a^2}\Big[P_a^i n_a^j+P_a^j n_a^i-\big(\delta^{ij}-n_a^i n_a^j\big)P_{a\,k}n_a^k\Big]+\frac{3}{r_a^3}\Big[\epsilon^{ikl}S_{a\,k}n_{a\,l}n_a^j+\epsilon^{jkl}S_{a\,k}n_{a\,l}n_a^i\Big]\right\},
\label{eq:by}
\end{equation}

where $r_a=|x-x_a|$, $n_a=(x-x_a)/r_a$, and $P_a$ and $S_a$ are the momentum and spin of hole $a$. The contraction $\Asq$ has a distinctive property, i.e. the presence of cross-terms between the two holes which have an indeterminate sign at any given point. Since the contraction is composed of multiple squared terms, the total must be non-negative, as the sum of squares of real numbers is always non-negative. The bounds of Section~\ref{sec:cert} require nothing more than this simple fact.

Following Brandt and Br\"ugmann \cite{brandt}, the conformal factor is written as,

\begin{equation}
\psi=1+\frac{m_1}{2r_1}+\frac{m_2}{2r_2}+u.
\label{eq:puncture}
\end{equation}

Here, $m_1$ and $m_2$ are the bare masses of the two black holes, and $u$ is a regular correction, approaching zero as the distance from the holes increases without bound. The corrective term vanishes when the momenta and spin angular momenta of the system are zero. The time-symmetric solution, i.e. $\psi_{\mathrm{BL}}$, is given by Brill and Lindquist \cite{brilllindquist}. In the limiting case here, the puncture equation (Eq.~\eqref{eq:puncture}) simplifies to this exact solution. The ADM (Arnowitt--Deser--Misner) mass can be computed in two ways. Each method provides a different, yet equally valid way of obtaining the ADM mass. Both methods produce the same result. One could read it from the asymptotic coefficient of the conformal factor. One could also integrate the Hamiltonian constraint, such that,

\begin{equation}
\MADM=m_1+m_2+2\lim_{r\to\infty}r\,u=m_1+m_2+\frac{1}{16\pi}\int\Asq\,\psi^{-7}\,\dd V.
\label{eq:gauss}
\end{equation}

We refer to the second expression as Gauss's law for the Hamiltonian constraint. The expression for the leading order mass excess can be obtained by substituting the Brill--Lindquist conformal factor into the integral, such that, 

\begin{equation}
E_0=\frac{1}{16\pi}\int\Asq\,\psi_{\mathrm{BL}}^{-7}\,\dd V.
\label{eq:e0}
\end{equation}

The expression can be simplified to a closed form $5P^2/8m+2S^2/5m^3$ for the case of a single puncture. However, the general expression does not have an explicit analytical form. Nevertheless, its parts are all recognised mathematical functions which can be integrated efficiently using quadrature techniques within a few milliseconds.

Here we consider the head-on family. The punctures sit on the $z$ axis at $z=\pm d/2$, with hole~1 at the positive end. There are two exact symmetries which arise from Eq.~\eqref{eq:by}. If either the momentum or both the spins are reversed, the resulting quantity is invariant, namely, the scalar contraction $\Asq$. As can be observed, this is a fundamental property of the system under consideration. This means the solution to the problem is invariant.

A further property of the constraint affects the architecture of the neural network. Here, we consider a solution denoted by $\psi$ which satisfies the Hamiltonian constraint, where the source of the constraint is $\Asq$. To facilitate further analysis, we introduce a positive constant, say $c$. Then $\psi'=\psi/c$ solves the same equation with the source divided by $c^{8}$. Now, close to hole~1, the singular term of hole~2 is nearly the constant $m_2/2d$, so the conformal factor there is approximately $c_1+m_1/2r_1$ with $c_1=1+m_2/2d$. After division by $c_1$, we observe that the neighbourhood of hole~1 can be seen as an isolated puncture, the parameters of which are rescaled, such that,

\begin{equation}
m'=\frac{m}{c},\qquad P'=\frac{P}{c^{4}},\qquad S'=\frac{S}{c^{4}},\qquad c_a=1+\frac{m_b}{2d}.
\label{eq:rescale}
\end{equation}

The analytical framework can further be extended to the second hole (hole~2) where the roles are inverted. The rescaling itself is exact. In order to continue, we introduce a suitable constant in place of the singular term associated with the other hole, and face an approximation. It ignores the variation of the term across the neighbourhood, and that variation has a relative order of $m_a/d$.

The location of the black holes can be determined once their apparent horizons are identified, which are defined as the outermost closed surfaces where the expansion of outgoing null geodesics vanishes \cite{thornburg,krishnan}. For a surface with flat unit normal $\hat s^i$ in the present setting, the expansion is,

\begin{equation}
\Theta=\psi^{-2}\big(\partial_i\hat s^i+4\,\hat s^i\partial_i\ln\psi\big)+\psi^{-6}\tilde A_{ij}\hat s^i\hat s^j.
\label{eq:theta}
\end{equation}

The area $A$ of the horizon gives the irreducible mass $\Mirr=\sqrt{A/16\pi}$ and the Christodoulou mass $M_H^2=\Mirr^2+S^2/(4\Mirr^2)$ \cite{christodoulou}. With a two-hole configuration, a new feature can be observed which is absent in the case of a single hole. As the separation is decreased, beyond a certain point, a third marginally trapped surface appears that is wrapped around both the punctures. As a result, the slice already contains a single black hole.

\section{Einstein-Net for two black holes}
\label{sec:net}

\begin{figure}
\centering
\includegraphics[width=0.98\textwidth]{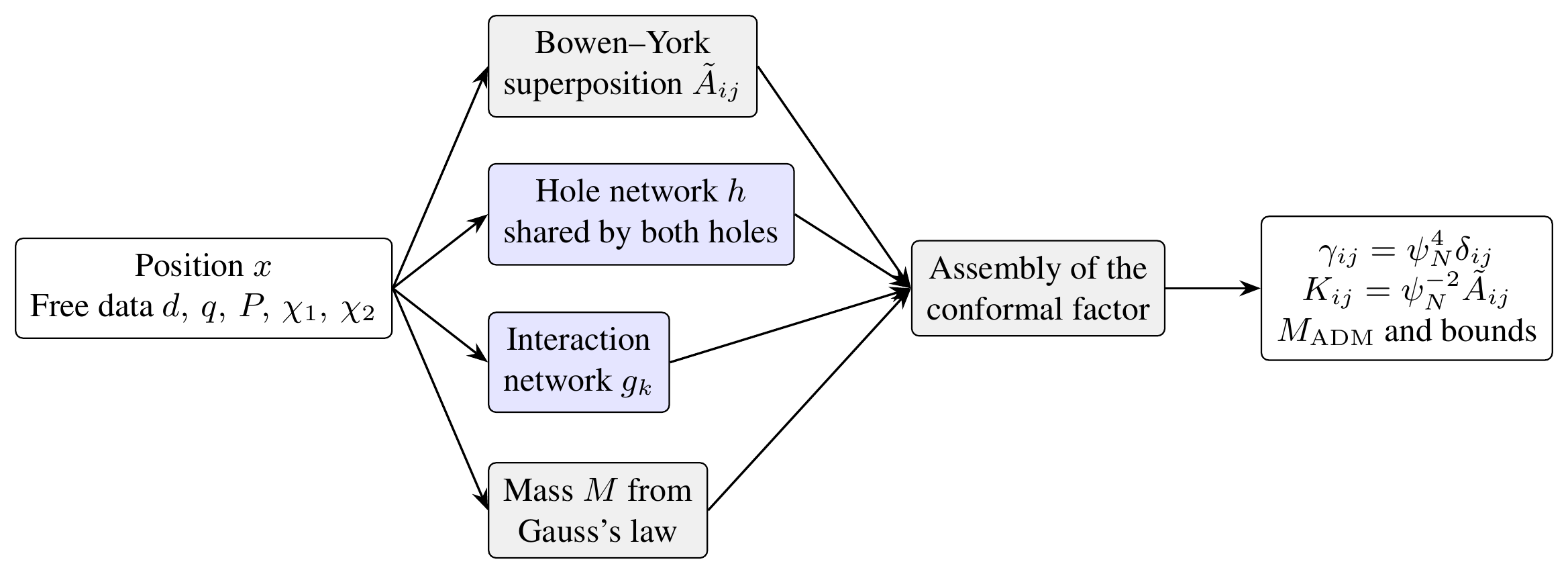}
\caption{Einstein-Net for two punctures. The grey blocks are fixed arithmetic, and the blue blocks are learnt. The Bowen--York tensor satisfies the momentum constraint in closed form. The hole network describes the neighbourhood of each puncture in rescaled local variables and its weights are shared between the two holes. The interaction network carries what superposition misses. The mass is the fixed point of Gauss's law and is not learnt from the residual.}
\label{fig:arch}
\end{figure}

The network does not predict the metric or the conformal factor directly. Instead, the network is used as a means of computing a series of regular scalar fields which are subsequently fed into a mathematical expression in order to compute the conformal factor, as shown in Figure~\ref{fig:arch}. The conformal factor is then given by,

\begin{equation}
\psiN=\frac{m_1}{2r_1}+\frac{m_2}{2r_2}+\exp(\tilde u),\qquad
\tilde u=\frac{M-1}{2}\sum_{a=1}^{2}f_a\frac{\erf(r_a/m_a)}{r_a}
+\sum_{a=1}^{2}c_a\,\alpha_a\,\rho_a^2\,h(\cdot)
+\rho^2\sum_{k=1}^{5}\mu_k\,g_k(\cdot).
\label{eq:assembly}
\end{equation}

Here, $M$ is the ADM mass, $f_1+f_2=1$ are the shares of the two holes in the leading order integral of Eq.~\eqref{eq:e0}, and $h$ and $g_k$ are the outputs of the two multilayer perceptrons. A closer look at the function $\tilde u$ shows that the three terms are very different and may be dealt with independently.

The ADM mass is carried by the first term. The function $\erf(r/m)/r$ is even and analytic in $r$, and it is smooth at the puncture, and it converges to $1/r$ reasonably fast, and so at large distances it behaves like $1/r$. Therefore, the coefficient of the $1/r$ term in $\psiN$ is $M/2$. Since the mass excess of the binary system is mainly located near the two black holes but not at the origin, we add a term for each puncture.

In this case, the second term is a superposition prior, which uses the rescaling procedure formulated by Eq.~\eqref{eq:rescale}. The network $h$ takes five inputs, namely the compactified local radius $\rho_a=m_a'/(m_a'+r_a)$, the squares of the two local coordinates divided by $(m_a'+r_a)^2$, and the squares of the rescaled momentum $P_a'/m_a'$ and spin $S_a'/m_a'^2$. The amplitude $\alpha_a=(P_a'/m_a')^2+(S_a'/m_a'^2)^2$ vanishes with the momentum and spin, and the factor $\rho_a^2$ makes the term decay as $r^{-2}$. Both holes use the same weights. This network learns once the shape of an isolated, boosted and spinning puncture. The assembly procedure then involves placing a suitably rescaled copy at each of the holes.

The interaction field is the third term, which includes what is not accounted for within the superposition. It involves the cross terms in $\Asq$ as well as the tidal distortion of each puncture by its counterpart. Note that the network $g$ has sixteen inputs. These are the compactified spatial coordinates around each puncture and the origin, the separation distance, the mass of the heavier hole and the five monomials, such that, 

\begin{equation}
\mu=\Big(\frac{P^2}{m_1^2},\ \frac{P^2}{m_2^2},\ \chi_1^2,\ \chi_2^2,\ \chi_1\chi_2\Big),
\label{eq:mu}
\end{equation}

suitably scaled. This network consists of four successive hidden layers, where each hidden layer has eighty neurons. The neurons, here, use the hyperbolic tangent ($\tanh$) to introduce non-linearity. The output layer has five units, one for each of the monomials in the underlying expression. Since the free data enter both networks only via these even combinations, both symmetries discussed in Section~\ref{sec:problem} hold exactly. This is of some importance. In networks that are approximately structurally symmetric, a non-negligible proportion of resources are usually dedicated to preserving this structural symmetry, even if the network is not perfectly symmetric. Once symmetry is broken, one must diagnose it after the event. The degree of asymmetry in a system can be quantified, as we have previously done within the context of equivariant quantum networks \cite{ugail2026access}. In combined form, the two networks have $29\,974$ trainable weights, of which $8\,769$ belong to the hole network.

Note that the spatial regularity of the output has effects on the gradient bound as discussed in Section~\ref{sec:cert}. Here the punctures are non-smooth, and the puncture inputs are functions of the distance $r_a$. The midpoint between any two holes is also not the same. Therefore, a function of the radial distance $r$ from the origin may be smooth with respect to $r$, but in Cartesian coordinates it generally has a conical kink at $r=0$. Here, when a kink appears, the residual grows in proportion to $1/|x|$ at the midpoint. To avoid this, we let each origin centred quantity be dependent on $r^2$, with,

\begin{equation}
\rho^2=\frac{L^2}{L^2+r^2},\qquad L=1+\frac{d}{2},
\label{eq:envelope}
\end{equation}

and with $\rho$ and $z\rho/L$ as the origin-centred inputs of the interaction network. These are smooth functions of position, while $\rho^2$ maintains the $r^{-2}$ decay. Hence the regular part $\psiN-m_1/2r_1-m_2/2r_2$ is infinitely differentiable everywhere except at the two punctures, where it is bounded and continuous.

\begin{theorem}[Properties by construction]
\label{thm:construction}
Let the weights of both networks and the value of $M$ be arbitrary. The initial data assembled from Eqs.~\eqref{eq:by} and \eqref{eq:assembly} satisfy the momentum constraint exactly. The conformal factor satisfies $\psiN>m_1/2r_1+m_2/2r_2>0$, so that the metric is positive definite away from the punctures, and its regular part is smooth away from the punctures and bounded at them. The data reduce to the Brill--Lindquist solution when $P=\chi_1=\chi_2=0$. They are asymptotically flat with $\psiN=1+M/2r+O(r^{-2})$, have vanishing total linear momentum, and are invariant under $P\to-P$ and under $(\chi_1,\chi_2)\to(-\chi_1,-\chi_2)$. The only equation that the data can violate is the Hamiltonian constraint.
\end{theorem}

The assembly formula gives each statement directly. The Bowen--York tensors fix both the momentum constraint and the ADM momenta. The exponential function ensures positivity in the system. When both momenta and spin components vanish, the coefficients $\alpha_a$ and $\mu_k$ also vanish. In this case, the mass parameter defined below becomes $M=1$. Therefore, we obtain $\tilde u=0$. From the expansion of the exponential function, we have the asymptotic form of the solution, since the last two terms of $\tilde u$ decay as $r^{-2}$ for a bounded network.

A simple way of estimating the mass is to apply a polynomial fit to Gauss's law. However, in our experience, using a polynomial function of the five free parameters produced relatively poor accuracy at the corners of the parameter space, with errors of up to $10^{-2}$. Therefore, we re-expressed the mass as the fixed point of Gauss's law, but this time using the network's self-generated output.\begin{equation}
M=1+\frac{1}{16\pi}\int\Asq\,\psiN(M)^{-7}\,\dd V,\qquad M^{(0)}=1+E_0\,\big(1+p(\theta)\big).
\label{eq:fixedpoint}
\end{equation}Assuming we have computed the leading order excess $E_0$ which is given by Eq.~\eqref{eq:e0}, an initial guess for the solution $M^{(0)}$ is obtained by a correction procedure using a polynomial $p$. This polynomial in the free data $\theta$ is equipped with $480$ coefficients, which are determined by a linear least squares fit. In order to facilitate further discussion, here we define the function $T(M)$, which is identical to the right-hand side of the first relation. Based on the iteration, we note that the integrand is dependent on $M$ only via the weak first term of $\tilde u$. Hence, the contraction of the iteration $M\leftarrow T(M)$ holds. As a result, we apply four iterations from the initial value with good results. In the tests presented in Section~\ref{sec:results}, we have used $1\,500$ test configurations, and the contraction factor of the first iteration has a median of $0.12$ with a maximum of $0.38$. After four iterations, the defect $|T(M)-M|$ has a median of $4\times10^{-8}$, a 95th percentile of $5\times10^{-6}$ and a largest value of $2.4\times10^{-4}$. Again, compared to sixteen iterations, the difference in $M$ has a median of $4\times10^{-8}$ and reaches $1.8\times10^{-4}$ at most. We note that iterating to convergence does not change the reported numerical values in the digits shown. The model only uses the initial value during the training phase, so iteration is bypassed, resulting in a reduction in computational cost per training iteration.

Here the shape networks are trained using only the Hamiltonian residual, i.e., without using any reference solutions or penalty terms in the optimisation. Here, the objective function is a Monte Carlo approximation of the squared $L^2$ norm of the residual such that, 

\begin{equation}
\mathcal L=\int R^2\,\dd V,\qquad R=\Delta\psiN+\tfrac18\,\Asq\,\psiN^{-7}.
\label{eq:loss}
\end{equation}

The computation of the Laplacian operator can be undertaken efficiently via automatic differentiation. The collocation points are generated using a mixture distribution of three distinct log-uniform shells. This composite distribution can be considered as a sum of different probability density functions. There is one shell at each of the punctures in the system, and there is another shell which is placed at the origin. The radii for the puncture shells vary between $0.02\,m_a$ and $200$. The weights for the mixture are set as $2/5$, $2/5$ and $1/5$. Then, the weighted samples can be obtained by a procedure in which each data point is assigned a weight based on the reciprocal of its density value. The free data are drawn afresh for every point from the training box, which is $0.5\le d\le12$ sampled log-uniformly, $1\le q\le4$, $0\le P\le0.2$ and $-0.8\le\chi_a\le0.8$. Note that at $q=4$ the lighter hole has $m_2=0.2$, so the upper limit on $P$ corresponds to $P/m_2=1$.

\begin{figure}
\centering
\includegraphics[width=0.82\textwidth]{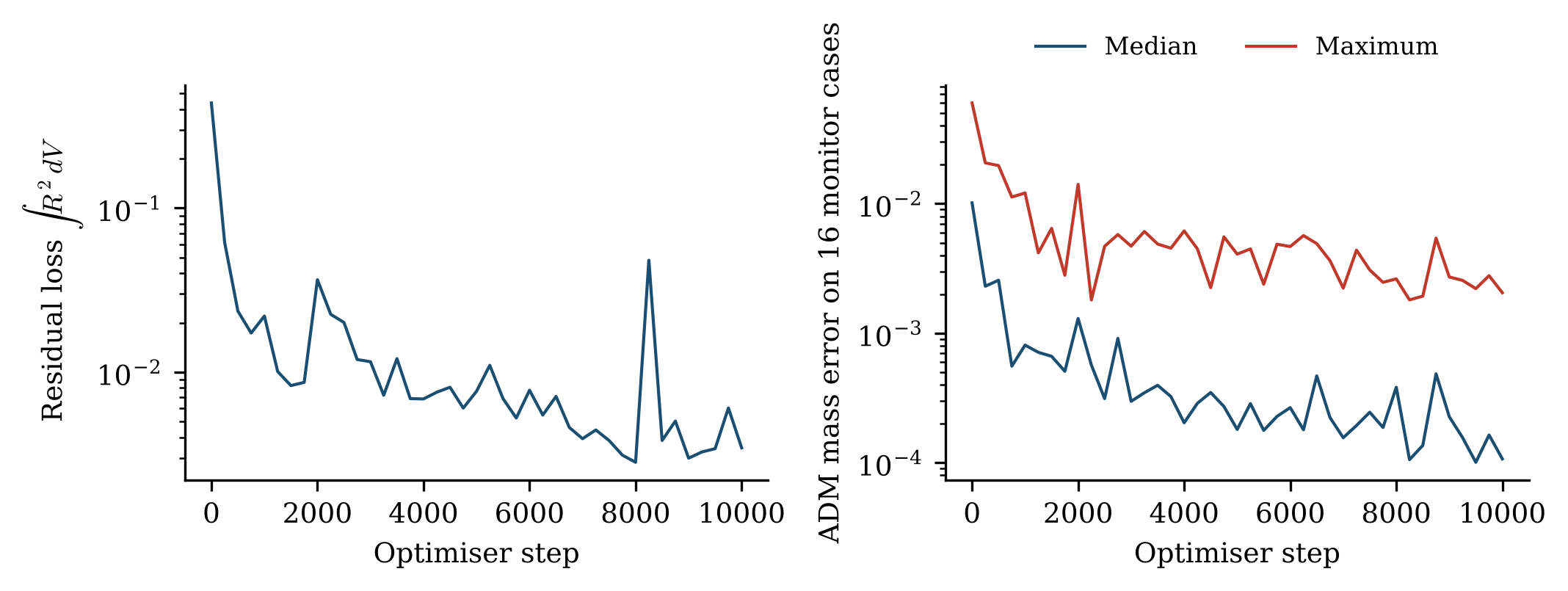}
\caption{Training history. Left, the residual loss of Eq.~\eqref{eq:loss}. Right, the ADM mass error on sixteen monitoring configurations whose reference masses were never used in the loss.}
\label{fig:training}
\end{figure}

We trained with Adam \cite{kingma} for $10\,000$ steps of $2\,048$ points, with the learning rate decayed from $2\times10^{-3}$ to $2\times10^{-5}$, refitting the polynomial of Eq.~\eqref{eq:fixedpoint} every hundred steps from one thousand fresh parameter sets. All computational procedures were carried out using the PyTorch framework \cite{paszke}. All computations were done in double precision arithmetic. The whole run took $49$ minutes on two CPU cores and reduced the loss from $0.44$ to about $3\times10^{-3}$, as shown in Figure~\ref{fig:training}. Our experiments show that the inclusion of a second order limited-memory BFGS phase does not improve the mass error metric. It is not employed in our optimisation procedure.

\section{Error bounds for the field, the mass and the gradient}
\label{sec:cert}

The trained network gives a conformal factor $\psiN$ for any choice of free data, and one must establish how far it can be from the exact solution $\psi$. The results we obtain apply to any solver, and an approximate solution $\psiN$ is defined as admissible if it is of the form\begin{equation}
\psiN=\frac{m_1}{2r_1}+\frac{m_2}{2r_2}+w,
\label{eq:admissible}
\end{equation}with the same bare masses as the exact problem, where $w$ is positive, bounded near each puncture, twice continuously differentiable away from the punctures and tends to one at infinity, and if its Hamiltonian residual $R=\Delta\psiN+\frac18\Asq\,\psiN^{-7}$ grows no faster than $1/r_a$ at each puncture and decays faster than $r^{-3}$ at infinity. The first requirement matters. An approximation with the wrong coefficient of $1/r_a$ at a puncture, e.g., $\psi_{\mathrm{BL}}+c/r_1$ when the momenta and spins vanish, has zero residual away from the punctures and yet a wrong field and a wrong mass. The usefulness of a residual as a measure of error depends on the inclusion of the prescribed singular structure in the approximating solution. This means that for the residual to accurately measure the difference between the approximate and the exact solution, the singular features of the exact solution must be carried by the approximating solution. By Theorem~\ref{thm:construction}, the output of Einstein-Net is admissible for any set of weights. A spectral solution of the puncture equation is also admissible.

Let $e=\psiN-\psi$ denote the error. After subtracting the exact constraint and applying the mean value theorem to the function $t^{-7}$, an error equation can be derived. The usefulness of this approach is to verify the accuracy of the approximation. From the above theorem, we can establish a rigorous mathematical relationship between the exact value and the approximate value of an expression.\begin{equation}
\Delta e+\bar V e=R,\qquad \bar V=-\tfrac78\,\Asq\,\bar\psi^{-8}\le0.
\label{eq:error}
\end{equation}The intermediate value $\bar\psi$ sits between the approximate field $\psiN$ and the exact field $\psi$ at each point. Here, though the number of holes may differ, the quantity $\Asq$ is always a sum of squares. Hence $\bar V$ is nonpositive, and the operator $\Delta+\bar V$ obeys the comparison principle \cite{gilbarg}. To get a computable estimate from the error equation, we need to establish a lower bound on the quantity $\bar\psi$. This allows one to derive a computable bound. Here the puncture problem offers a convenient one. The regular part $u$ of the exact solution satisfies $\Delta u\le0$ and vanishes at infinity, so $u\ge0$ and therefore $\psi\ge\psi_{\mathrm{BL}}$. Combining this with the pointwise bound below, we define,

\begin{equation}
\psi_\star=\max\big\{\psiN-\Nc,\ \min\{\psiN,\psi_{\mathrm{BL}}\}\big\},
\label{eq:psistar}
\end{equation}

which is positive at every point of the slice and is a lower bound for $\psi$, for $\psiN$ and for every value between them.

\begin{proposition}[Bound on the field and the mass]
\label{prop:bound}
Let $\tilde A_{ij}$ be any superposition of Bowen--York tensors and let $\psiN$ be admissible with residual $R$. Let $\Nc(x)=\frac{1}{4\pi}\int|R(y)|\,|x-y|^{-1}\,\dd y$ be the Newton potential of $|R|$. Then, at every point of the slice,
\begin{equation}
|e(x)|\le \Nc(x),
\label{eq:sup}
\end{equation}
and the ADM mass $M_N$ read from $\psiN$ satisfies
\begin{equation}
|M_N-\MADM|\le B_M,\qquad B_M=\frac{1}{2\pi}\left(\Big|\int R\,\dd V\Big|+\int\tfrac78\,\Asq\,\psi_\star^{-8}\,\Nc\,\dd V\right). \label{eq:massbound}
\end{equation}
\end{proposition}

Note that the mass bound carries no positivity condition of the form $\psiN>\Nc$. The bound is guaranteed to exist, whatever the quality of the approximation, given that $\psi_\star$ is positive everywhere. Thus, for any admissible approximation, a well-defined bound exists, regardless of the accuracy of the approximation in question. The first term of $B_M$ can be explained simply. Integrating the residual of an admissible approximation, having an asymptotic mass coefficient $M$, gives $\int R\,\dd V=2\pi[T(M)-M]$. Here, $T$ is the Gauss-law map which was introduced in Eq.~\eqref{eq:fixedpoint}. Therefore, the first term equals the defect $|T(M)-M|$, which vanishes at an exact fixed point. The propositions do not require a fixed point. They apply to an output generated after a given number of iterations through the residual of that output. The second result is new. It concerns the derivative of the error.

\begin{proposition}[Bound on the gradient]
\label{prop:grad}
Under the assumptions of Proposition~\ref{prop:bound}, at every point $x$ other than the punctures near which $R$ is bounded,
\begin{equation}
|\nabla e(x)|\le G(x),\qquad G(x)=\frac{1}{4\pi}\int\frac{|R(y)|+\tfrac78\,\Asq\,\psi_\star^{-8}\,\Nc(y)}{|x-y|^{2}}\,\dd y. \label{eq:grad}
\end{equation}
\end{proposition}

The proof, along with the necessary mathematics and reasoning, is contained in Appendix~\ref{app:proof}. The kernel $|x-y|^{-2}$ is integrable under the assumption of a bounded density, but this property does not extend to densities that increase as $1/|x-y|$. This is why the bound on the gradient is stated where the residual is bounded. The regularity of the network, as discussed in Section~\ref{sec:net}, ensures that the required condition is always satisfied, except at the punctures. The gradient bound is of importance because of what it gives at the horizon. Proposition~\ref{prop:bound} alone does not provide any information about the expansion of Eq.~\eqref{eq:theta}, which contains the gradient of $\psi$.

\begin{corollary}[A surface of the approximate data in the exact data]
\label{cor:horizon}
Let $\mathcal S$ be any closed surface that avoids the punctures and let $\Theta_N$ and $\Theta$ be its expansions in the approximate and the exact data. Then, pointwise on $\mathcal S$,
\begin{equation}
|\Theta-\Theta_N|\le\frac{2|\partial_i\hat s^i|}{\psi_\star^{3}}\Nc+\frac{12|\hat s^i\partial_i\psiN|}{\psi_\star^{4}}\Nc+\frac{6|\tilde A_{ij}\hat s^i\hat s^j|}{\psi_\star^{7}}\Nc+\frac{4}{\psi_\star^{3}}G,
\label{eq:thetabound}
\end{equation}
and the area of $\mathcal S$ in the exact data lies between $\oint\max\{\psiN-\Nc,\psi_{\mathrm{BL}}\}^4\,\dd A$ and $\oint(\psiN+\Nc)^4\,\dd A$, where $\dd A$ is the flat area element.
\end{corollary}

In view of an approximation with a given horizon $\mathcal S$, we note that when $\Theta_N=0$, the right hand side of the inequality in Eq.~\eqref{eq:thetabound} is an upper bound for the expansion of this surface in the exact data. The identified surface is an almost marginally trapped surface of the solution to the true problem with a stated tolerance, and its area in the true metric is enclosed as above. Note that this statement concerns one fixed coordinate surface which is considered in both the approximate and exact geometrical descriptions. This approach does not provide the location of the apparent horizon in the exact data, or an enclosure of its area. For such a result, one needs to show that the stability operator of the horizon has an inverse, which we have not established. The first three terms of Eq.~\eqref{eq:thetabound} are due to Proposition~\ref{prop:bound} while the fourth requires the additional results obtained in Proposition~\ref{prop:grad}.

The statements made in this paper can be categorised at three different levels, as shown in Table~\ref{tab:levels}. The propositions and the corollary are theorems about the continuum problem, which hold for every admissible approximation and involve the exact integrals $\Nc$, $B_M$ and $G$. The computed quantities are the numerical values of the integrals in question, $\hat\Nc$, $\hat B_M$ and $\hat G$, which are referred to as evaluated bounds. The existence of an inequality between the true error and an exact integral does not automatically imply the existence of the same inequality for a quadrature approximation. The evaluated bounds are estimators supported by convergence studies and comparisons with the known solutions, and they are not to be seen as enclosures. In all the cases we have tested, the evaluated bounds are greater than the true error, which is an empirical finding. This aside, to obtain a guaranteed numerical bound for a given output, one would need to go back to the integration over the quadrature cells, but this time using interval arithmetic, along with a verified bound on the residual between the nodes, which we do not discuss here.

\begin{table}
\centering
\caption{The status of each kind of statement made in this paper.}
\label{tab:levels}
\begin{tabular}{p{0.2\textwidth}p{0.42\textwidth}p{0.28\textwidth}}
\toprule
Level & Statement & Supported by\\
\midrule
Rigorous & Properties of the output for any weights. Bounds $\Nc$, $B_M$, $G$ and the surface estimates for any admissible approximation. & Proofs, Theorem~\ref{thm:construction}, Propositions~\ref{prop:bound} and \ref{prop:grad}, Corollary~\ref{cor:horizon}\\
Evaluated & The numbers $\hat\Nc$, $\hat B_M$, $\hat G$ computed by quadrature from the residual at the nodes. & Manufactured solutions and convergence studies, Appendix~\ref{app:num}\\
Empirical & The evaluated bounds exceed the measured error in all tested configurations. Accuracy figures and horizon comparisons. & Independent test sets, Section~\ref{sec:results}\\
Statistical & The acceptance rule meets its risk target with stated confidence for inputs drawn from the training distribution. & Learn-then-Test calibration and held-out validation\\
\bottomrule
\end{tabular}
\end{table}

The integrals can be numerically evaluated using the Gauss--Legendre product rule (see Appendix~\ref{app:ref}), and the integration is undertaken in the prolate spheroidal coordinate system. The final arrangement of nodes is such that the nodes are tightly arranged around both punctures as well as extending further outwards to large radii. Due to the axial symmetry of the problem, we can undertake an analytical azimuthal integration of each of the kernels. As a result, we have, for the kernel $|x-y|^{-1}$, a closed form containing a complete elliptic integral. The kernel $|x-y|^{-2}$ has an elementary expression. In the above formulation, the contribution of each cell to the potential at its own node is replaced by a rearrangement bound; see Appendix~\ref{app:num}. This device also extends to field points that do not coincide with the nodes, where the same bound can be utilised. The default rule uses $64\times40$ nodes and runs in about a tenth of a second.

The proposed method also includes a complementary statistical acceptance criterion. In this case, the evaluated mass bound $\hat B_M$ is a proxy for our case. An output is accepted when $\hat B_M\le\lambda$. Here, $\tau$ represents the tolerance parameter for the permissible deviation in mass. There are two different risks. One must define both. The event $A_\lambda$ is that the output is accepted. The event $F_\tau$ is that the mass error of the output is over the tolerance $\tau$.\begin{equation}
r_{\mathrm{joint}}(\lambda)=\Pr(A_\lambda\cap F_\tau),\qquad r_{\mathrm{acc}}(\lambda)=\Pr(F_\tau\mid A_\lambda)=\frac{r_{\mathrm{joint}}(\lambda)}{\Pr(A_\lambda)}.
\label{eq:risks}
\end{equation}The first is the probability that a randomly selected configuration is accepted yet incorrect. The second is the rate of acceptance failures, which is the proportion of user accepted outputs that are incorrect. It is the higher of the two failure probabilities. It is this second risk that matters in use, and it is the one we calibrate. To decide the best threshold value, we utilised the Learn-then-Test procedure, proposed by Angelopoulos et al.\ \cite{angelopoulos2021}. A calibration dataset is used to decide the appropriate value for the threshold parameter. The candidate thresholds are a grid of $61$ values between $10^{-4}$ and $10^{-1}$, equally spaced on the log scale. The grid was pre-defined. This was done before any data were analysed. For each candidate we test the hypothesis $r_{\mathrm{acc}}(\lambda)>\delta$ with an exact binomial test whose number of trials is the number of accepted calibration cases. Since the conditional risk function is not necessarily monotonic with respect to $\lambda$, we do not rely on an ordering of the hypotheses. To control the family-wise error, each hypothesis is tested at level $\alpha/61$. This ensures the overall probability of Type I errors is kept below the level $\alpha$. The largest rejected threshold is then selected. For comparison, we also conducted hypothesis testing for the case where the selection controls the joint risk. We tested the hypotheses one at a time, in increasing order of $\lambda$ and setting the level at $\alpha$. Here, each individual calibration case is a trial. The frozen rule is then tested on an independent test dataset, and a one-sided Clopper--Pearson limit for $r_{\mathrm{acc}}$ is constructed \cite{clopper}. Both the calibration guarantee and the held-out test are only valid if one can assume that the inputs are sampled from the training distribution.

\section{Experiments and results}
\label{sec:results}

In this study, all benchmarking exercises are carried out in comparison to an independent spectral solver we have developed, and details of the underlying methodology are provided in Appendix~\ref{app:ref}. This solver follows the computational scheme proposed by Ansorg et al.\ \cite{ansorg}, using a single domain. We performed computations in the prolate spheroidal coordinate system. The solver is restricted to axisymmetry. With the second hole removed, it returns $\MADM=1.124806959$ for $P=0.4\,m$ and $S=0.3\,m^2$, in agreement with the value $1.12481$ from an independent single-puncture solver of different construction. 

\subsection{Exactness, accuracy and the role of the prior}
\label{sec:accuracy}

Firstly, we verify the properties of Theorem~\ref{thm:construction}. When the momenta and spins are set to zero, one finds that the largest relative difference between the network's output and the exact Brill--Lindquist solution is exceptionally small ($2.2\times10^{-16}$) over all five thousand points. This small difference is found in both cases, i.e. when using the trained weights as well as when using randomly generated weights and mass coefficients. The reversal of the momentum or the simultaneous reversal of both spins resulted in an output that remained exactly unchanged. f

\begin{table}
\centering
\caption{Accuracy on $1\,500$ independent test configurations. The mass excess $\MADM-1$ of these configurations has a median of $0.054$ and a maximum of $0.20$.}
\label{tab:accuracy}
\begin{tabular}{lccc}
\toprule
Quantity & Median & 95th percentile & Maximum\\
\midrule
ADM mass error, fixed point of Gauss's law & $1.6\times10^{-4}$ & $2.1\times10^{-3}$ & $1.1\times10^{-2}$\\
ADM mass error, starting value $M^{(0)}$ alone & $3.4\times10^{-4}$ & $2.7\times10^{-3}$ & $1.9\times10^{-2}$\\
Relative mass error & $1.6\times10^{-4}$ & $1.8\times10^{-3}$ & $9.4\times10^{-3}$\\
$\sup|\psiN-\psi|$ over $r<50$ & $2.5\times10^{-3}$ & $7.5\times10^{-3}$ & $2.8\times10^{-2}$\\
\bottomrule
\end{tabular}
\end{table}

The results in Table~\ref{tab:accuracy} show the performance metrics of the model. The median error for the ADM mass was $1.6\times10^{-4}$. With a total of  $1\,500$ tests, $1\,316$ had a mass error below $10^{-3}$, and $1\,143$ had a more accurate mass estimation with the reported error below $5\times10^{-4}$. 

\begin{figure}
\centering
\includegraphics[width=0.95\textwidth]{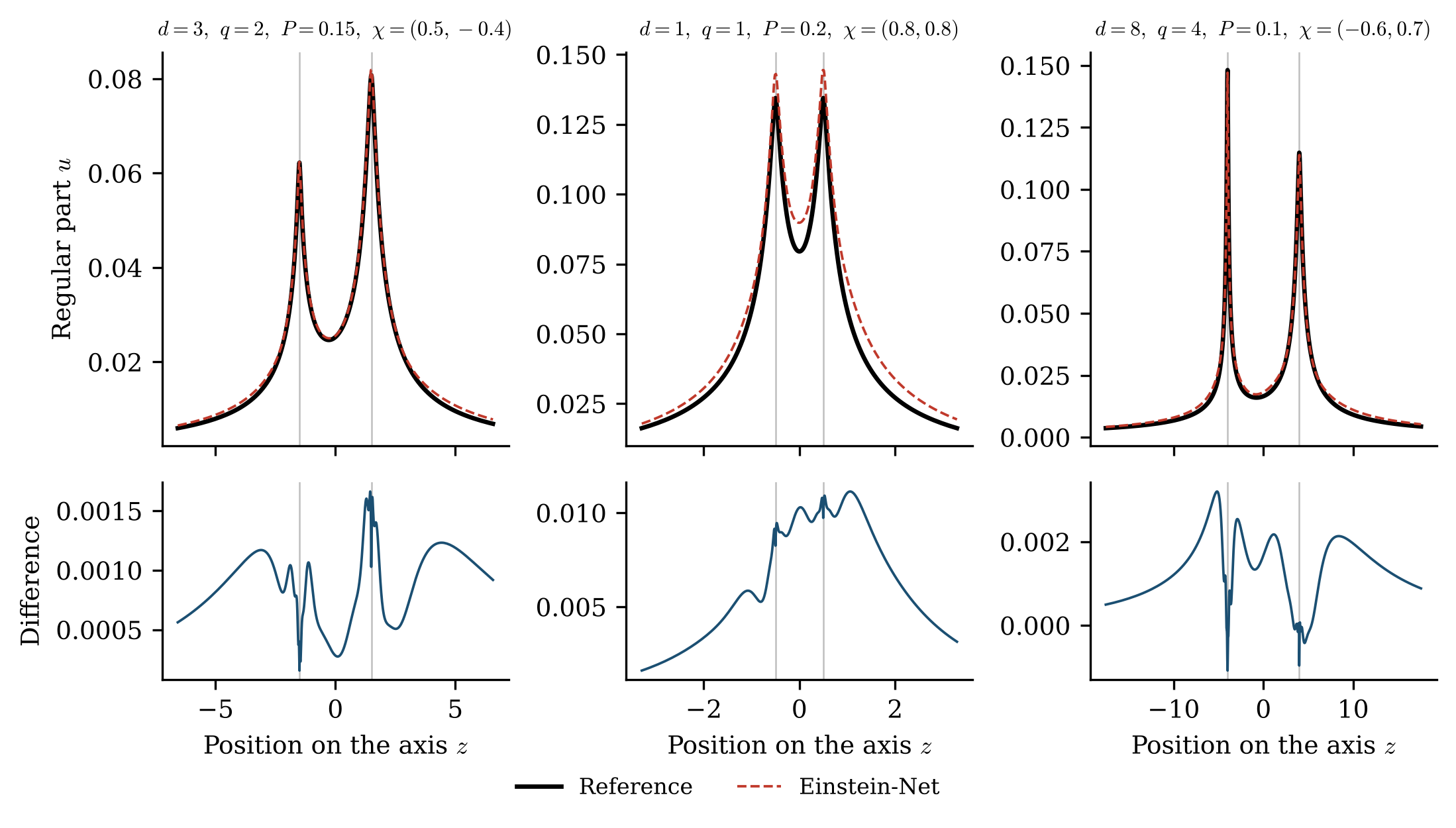}
\caption{The regular part $u$ of the conformal factor along the axis for three binaries, from the network and from the reference solver. The lower panels show the difference, and the grey lines mark the punctures.}
\label{fig:profiles}
\end{figure}

Figure~\ref{fig:profiles} shows some of the results. For three rather different binary systems, the regular part $u$ along the axis of symmetry is reproduced closely. The largest differences between the two solutions occur at the punctures and between them. Our initial experiments showed that increasing the length of training time did not have a noticeable effect on the size of the tail. The preliminary results suggest that simply increasing the length of training may not be the solution to this problem. This matter will be revisited in the discussion of its repercussions presented in Section~\ref{sec:horizons}.

\begin{figure}
\centering
\includegraphics[width=\textwidth]{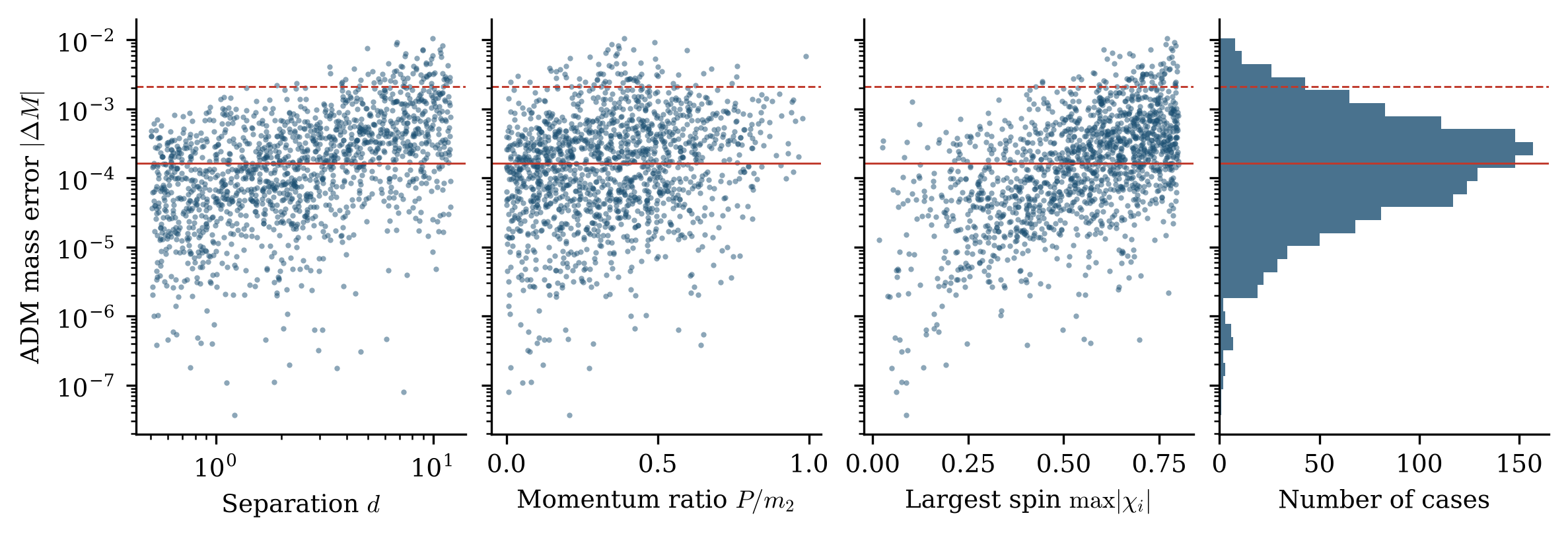}
\caption{The ADM mass error of the $1\,500$ test configurations against the separation, the momentum relative to the mass of the lighter hole, and the larger of the two spin magnitudes, with its distribution on the right. The solid and dashed lines mark the median and the 95th percentile.}
\label{fig:accuracy}
\end{figure}

Further results from our experiments are presented in Table~\ref{tab:ablation}, which summarises our findings. At this equal budget, the prior lowers the residual loss by a factor of $3.3$ and the median mass error by a factor of two, and it reduces the largest error from $3.5\times10^{-2}$ to $8.9\times10^{-3}$. 

\begin{table}
\centering
\caption{The contribution of the superposition prior at an equal budget of $1\,500$ optimiser steps from the same seed, evaluated on three hundred test configurations.}
\label{tab:ablation}
\begin{tabular}{lcccccc}
\toprule
 & & \multicolumn{2}{c}{ADM mass error} & \multicolumn{3}{c}{Median mass error by separation}\\
Model & Residual loss & Median & Maximum & $d<1.5$ & $1.5\le d<4$ & $d\ge4$\\
\midrule
With the prior & $1.3\times10^{-2}$ & $1.0\times10^{-3}$ & $8.9\times10^{-3}$ & $3.8\times10^{-4}$ & $1.0\times10^{-3}$ & $3.0\times10^{-3}$\\
Interaction network alone & $4.2\times10^{-2}$ & $2.1\times10^{-3}$ & $3.5\times10^{-2}$ & $5.8\times10^{-4}$ & $2.5\times10^{-3}$ & $8.1\times10^{-3}$\\
\bottomrule
\end{tabular}
\end{table}

\subsection{The evaluated bounds and their verification}
\label{sec:bounds}

\begin{figure}
\centering
\includegraphics[width=\textwidth]{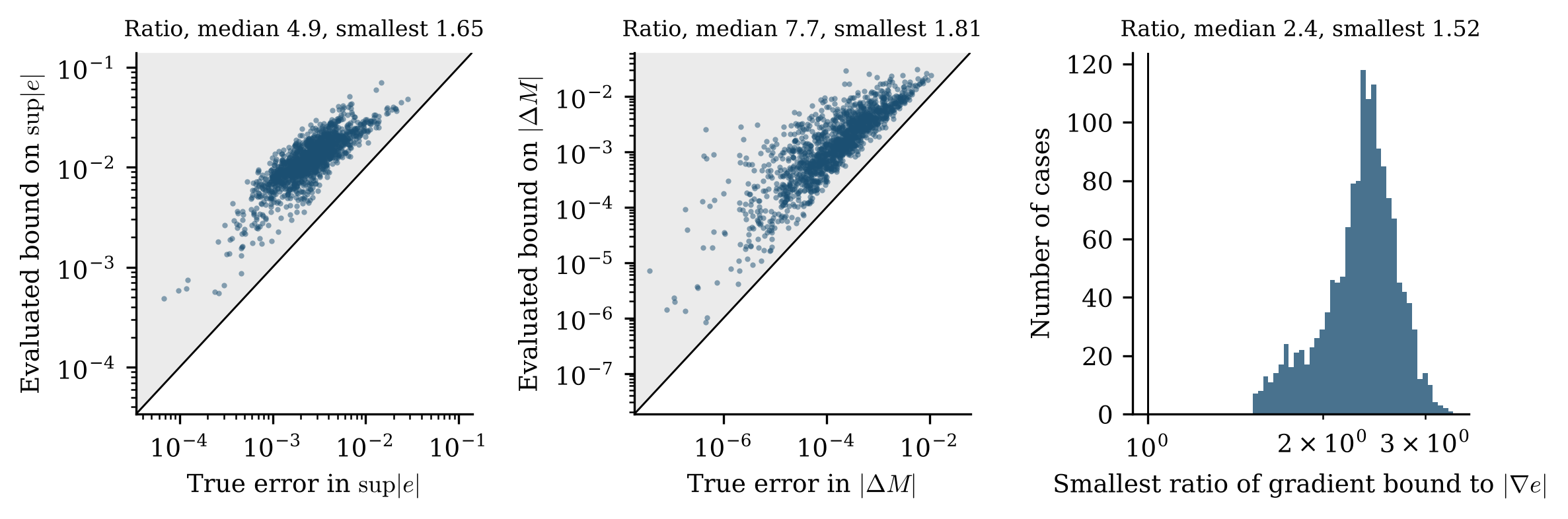}
\caption{The evaluated bounds against the true error. Left, the supremum of the error in $\psi$. Centre, the error in the ADM mass. A valid bound lies in the shaded region above the diagonal. Right, the distribution of the smallest ratio of the evaluated gradient bound to the true gradient error in each configuration. The median and the smallest ratio are given above each panel.}
\label{fig:bound}
\end{figure}

Here we compare the evaluated error bounds of Section~\ref{sec:cert} with the actual error in practical experiments. We computed the network's residual and then computed $\hat\Nc$, $\hat B_M$ and $\hat G$ for each of the $1\,500$ test configurations, which are then compared to the true error (against a reference solution), and the results are displayed in Table~\ref{tab:bounds}. This information is also graphed to further illustrate the point in Figure~\ref{fig:bound}.

\begin{table}
\centering
\caption{The evaluated bounds against the true error on $1\,500$ test configurations. For the gradient, the ratio is the smallest value over all quadrature nodes with $r<50$ that lie at least $10^{-3}$ from a puncture.}
\label{tab:bounds}
\begin{tabular}{lccc}
\toprule
Evaluated bound & Above the error in & Median ratio of bound to error & Smallest ratio\\
\midrule
$\sup\hat\Nc$ against $\sup|e|$ & $1500$ of $1500$ & $4.9$ & $1.65$\\
$\hat B_M$ against the ADM mass error & $1500$ of $1500$ & $7.7$ & $1.81$\\
$\hat G$ against $|\nabla e|$, pointwise & $1500$ of $1500$ & $2.4$ & $1.52$\\
\bottomrule
\end{tabular}
\end{table}

All three evaluated bounds were above the true error in every case, and the same was true of the $1\,500$ calibration configurations. The bound on the field overestimated the true supremum by a factor of $4.9$ in the median and never by less than $1.65$. The mass bound is somewhat looser, with a median factor of $7.7$ and a median value of $1.5\times10^{-3}$. The first term, the fixed point defect, is negligible. It contributed $0.003$ per cent of $\hat B_M$ in the median and $0.8$ per cent at most, and with the second term alone the median and smallest ratios are unchanged at $7.7$ and $1.81$. The looseness therefore comes from the second term of Eq.~\eqref{eq:massbound}, in which the error $e$ is replaced by its pointwise bound $\Nc$. The true mass error is an integral of $\bar Ve$, in which regions of positive and negative error partly cancel, and this cancellation is lost in the bound.

The most challenging part of the analysis was the numerical assessment of the new gradient bound. The comparison above was made at the quadrature nodes. The kernel is more singular than that of the potential. Convergence of a mass's value in the reference solver does not give information about its derivative. Thus, we performed a separate investigation consisting of three parts. First, to verify the accuracy of kernel evaluation, we used a manufactured density function for which an exact solution is available (see Appendix~\ref{app:num}), and we evaluated the function at the quadrature nodes as well as at points away from these nodes. Second, we converged the gradient of the reference solution independently. Thirdly, for sixteen different configurations (the eight with the smallest ratio listed in Table~\ref{tab:bounds} and eight randomly selected configurations), we compared $\hat G$ to the true gradient error at some $1\,400$ independent points per configuration, which were not located at the quadrature nodes. These points were generated in shells around each puncture, within a sphere of radius $0.05$ centred at the midpoint, and on both horizons of the network's data set. To ensure the reliability of our results, we repeated the above evaluation using three different quadrature rules.

Our study reveals the following results, which are summarised in Table~\ref{tab:gradstudy} for the benefit of the reader. Overall, for $22\,848$ points, the evaluated gradient bound was above the true gradient error, and the smallest ratio was $1.52$ for each of the three rules. Between the default and the finest rule, $\hat G$ changed by $1.7$ per cent in the median, with larger changes of up to a third confined to isolated points that lie close to a node of one of the rules. Near the midpoint, the minimum ratio was found to be $4.8$. Moreover, the value on the horizons was $2.3$. The gradient bound is therefore not especially loose on the horizon itself, and in Section~\ref{sec:horizons} we will come back to this point. These are checks of an estimator. It is clear that the minimal ratio is stable under refinement of the quadrature. The results obtained from the experiments show that the evaluated bound consistently exceeded the true error at each of the tested points. This is evidence of reliability. Note, however, that the evaluated bound is not an enclosure.

\begin{table}
\centering
\caption{Verification of the evaluated gradient bound at independent points in sixteen configurations. The ratio is $\hat G/|\nabla e|$ and the change in $\hat G$ is relative to the finest rule.}
\label{tab:gradstudy}
\begin{tabular}{lccc}
\toprule
Quadrature rule & $48\times30$ & $64\times40$ & $96\times60$\\
\midrule
Smallest ratio over all $22\,848$ points & $1.52$ & $1.52$ & $1.52$\\
Median over configurations of the smallest ratio & $1.79$ & $1.88$ & $1.88$\\
Median change in $\hat G$, largest over configurations & $3.7$ per cent & $2.3$ per cent & reference\\
\midrule
Smallest ratio near the midpoint, finest rule & \multicolumn{3}{c}{$4.8$}\\
Smallest ratio on the horizons, finest rule & \multicolumn{3}{c}{$2.3$}\\
Largest change of the reference gradient from $n=36$ to $n=56$ & \multicolumn{3}{c}{$5\times10^{-5}$}\\
\bottomrule
\end{tabular}
\end{table}

To investigate the extrapolation properties of the bounds we have evaluated, Table~\ref{tab:extrap} takes one parameter at a time beyond its range from a single base configuration. We have also generated one hundred configurations for each of four directions (separation, momentum, mass ratio, and spin) with the remaining parameters drawn randomly within the specified limits. We record the statistical information in Table~\ref{tab:extrapstats}. As the parameters are extended further beyond their limits, the errors also increase. The median of the errors for the separation, momentum, and mass ratio directions are of the order $10^{-3}$ or smaller. In the case of the spin direction, the error is approximately four times larger. We have detected sporadic large errors, with the largest being $0.15$ when the mass ratio is beyond the training range. In all of the four hundred instances we have examined, the evaluated bound stayed above the error. Furthermore, we note that as the model accuracy degrades, the evaluated bound also increases. This behaviour is observed without any knowledge of the training domain's boundaries. The positivity of $\psi_\star$ ensures a bound in every case, regardless of the accuracy of the prediction.

\begin{table}
\centering
\caption{The evaluated mass bound outside the training region for one base configuration, $d=4$, $q=2$, $P=0.1$, $\chi_1=\chi_2=0.4$, with one parameter varied at a time. For the row labelled $\chi$, both spins take the stated value.}
\label{tab:extrap}
\begin{tabular}{lcccccc}
\toprule
Varied & Value & In box & $M_N$ & $\MADM$ (reference) & True error & $\hat B_M$\\
\midrule
$d$ & $12$ & yes & $1.07212$ & $1.07278$ & $6.6\times10^{-4}$ & $3.5\times10^{-3}$\\
$d$ & $16$ & no & $1.07427$ & $1.07501$ & $7.4\times10^{-4}$ & $4.0\times10^{-3}$\\
$d$ & $24$ & no & $1.07656$ & $1.07738$ & $8.3\times10^{-4}$ & $4.9\times10^{-3}$\\
$d$ & $40$ & no & $1.07853$ & $1.07939$ & $8.6\times10^{-4}$ & $5.8\times10^{-3}$\\
$P$ & $0.2$ & yes & $1.09235$ & $1.09287$ & $5.1\times10^{-4}$ & $4.6\times10^{-3}$\\
$P$ & $0.25$ & no & $1.11604$ & $1.11658$ & $5.4\times10^{-4}$ & $9.2\times10^{-3}$\\
$P$ & $0.3$ & no & $1.14473$ & $1.14387$ & $8.6\times10^{-4}$ & $1.7\times10^{-2}$\\
$P$ & $0.4$ & no & $1.22136$ & $1.20669$ & $1.5\times10^{-2}$ & $7.0\times10^{-2}$\\
$\chi$ & $0.8$ & yes & $1.16194$ & $1.16076$ & $1.2\times10^{-3}$ & $1.0\times10^{-2}$\\
$\chi$ & $0.9$ & no & $1.19237$ & $1.18948$ & $2.9\times10^{-3}$ & $2.4\times10^{-2}$\\
$\chi$ & $1$ & no & $1.21956$ & $1.21865$ & $9.1\times10^{-4}$ & $1.4\times10^{-1}$\\
$\chi$ & $1.2$ & no & $1.23414$ & $1.27739$ & $4.3\times10^{-2}$ & $9.9\times10^{-1}$\\
$q$ & $4$ & yes & $1.06601$ & $1.06617$ & $1.6\times10^{-4}$ & $2.0\times10^{-3}$\\
$q$ & $5$ & no & $1.06922$ & $1.06941$ & $1.9\times10^{-4}$ & $2.4\times10^{-3}$\\
$q$ & $6$ & no & $1.07220$ & $1.07238$ & $1.8\times10^{-4}$ & $3.0\times10^{-3}$\\
$q$ & $8$ & no & $1.07789$ & $1.07765$ & $2.5\times10^{-4}$ & $5.5\times10^{-3}$\\
\bottomrule
\end{tabular}
\end{table}

\begin{table}
\centering
\caption{Extrapolation statistics. In each row, one hundred configurations have one parameter drawn uniformly from the stated range outside the training box and the others drawn from the training distribution.}
\label{tab:extrapstats}
\begin{tabular}{lccccc}
\toprule
Parameter outside the box & Median error & Largest error & Median $\hat B_M$ & Bound above error & Smallest ratio\\
\midrule
$12\le d\le40$ & $1.2\times10^{-3}$ & $1.5\times10^{-2}$ & $1.3\times10^{-2}$ & $100$ of $100$ & $2.75$\\
$0.2\le P\le0.3$ & $8.6\times10^{-4}$ & $2.2\times10^{-2}$ & $6.9\times10^{-3}$ & $100$ of $100$ & $1.85$\\
$0.8\le|\chi_1|\le1$ & $3.7\times10^{-3}$ & $4.6\times10^{-2}$ & $1.3\times10^{-2}$ & $100$ of $100$ & $2.13$\\
$4\le q\le8$ & $4.5\times10^{-4}$ & $1.5\times10^{-1}$ & $3.6\times10^{-3}$ & $100$ of $100$ & $1.76$\\
\bottomrule
\end{tabular}
\end{table}

\subsection{The acceptance rule}

\begin{figure}
\centering
\includegraphics[width=0.5\textwidth]{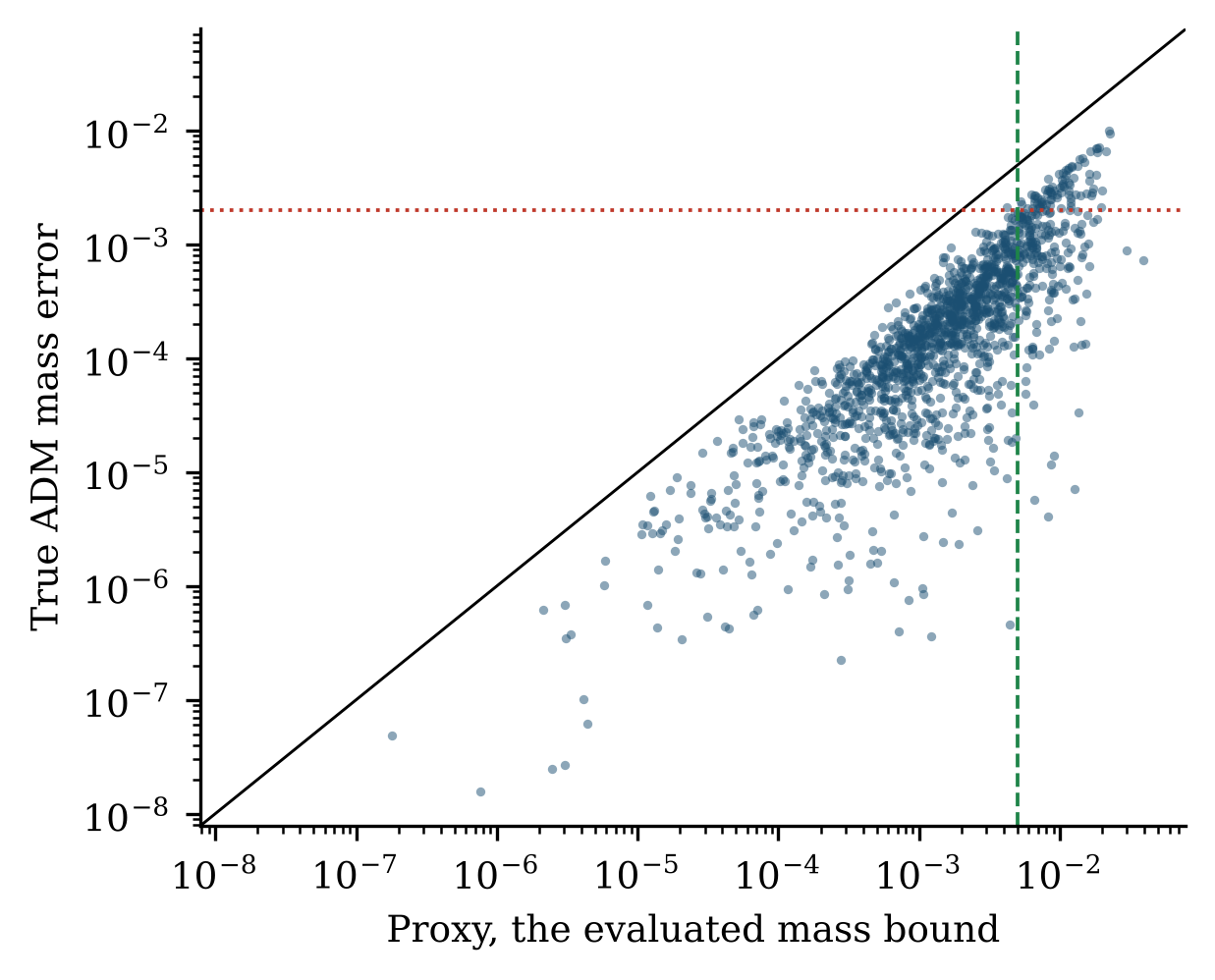}
\caption{Calibration of the acceptance rule at $\tau=2\times10^{-3}$. Each point is a calibration configuration, with the evaluated mass bound as the proxy. The dotted line is the tolerance, the dashed line the selected threshold, and on the solid line the bound equals the error.}
\label{fig:gate}
\end{figure}

To determine the acceptance rule, we assumed a risk target of $\delta=0.01$, and required a confidence of $95$ per cent. Using the procedures described in Section~\ref{sec:cert}, we determine the threshold value on the calibration set. The results from Table~\ref{tab:gate} show the performance of the model through the use of both calibration methods for various tolerances. The calibration data is plotted in Figure~\ref{fig:gate}. Having calibrated the conditional risk $r_{\mathrm{acc}}$, the frozen rule at $\tau=10^{-3}$ accepted $935$ out of $1\,500$ test configurations with one failing. Hence we have a one-sided upper confidence limit of $0.51$ per cent on the failure probability among accepted outputs. At $\tau=2\times10^{-3}$ the rule accepts $1\,242$ with one failure, a limit of $0.38$ per cent. At $\tau=5\times10^{-4}$ we cannot select a threshold, indicating the accuracy of the network rather than a defect of the procedure. Results suggest that the trained network can be offered at a mass tolerance of $10^{-3}$ for about six configurations out of ten. Increasing the tolerance to $2\times10^{-3}$ increases this to about eight out of ten.

The lower section of the table is instructive. When the joint risk is calibrated, the selected threshold values are larger, and more outputs are accepted. However, the guarantee concerns a different risk metric. At $\tau=10^{-3}$, the rule so obtained had seven failures among $1\,095$ accepted test outputs, and its limit on the conditional failure probability is $1.2$ per cent, above the target. The one per cent target is naturally read as a statement about accepted outputs. For this reason, we advise that conditional calibration be undertaken.

\begin{table}
\centering
\caption{The acceptance rule with a risk target of one per cent and a confidence of $95$ per cent, on $1\,500$ calibration and $1\,500$ test configurations. The last column is the one-sided Clopper--Pearson limit on the failure probability among accepted test outputs.}
\label{tab:gate}
\begin{tabular}{lcccccc}
\toprule
Risk calibrated & $\tau$ & Threshold $\lambda$ & Accepted, calibration & Accepted, test & Failures, test & Upper limit\\
\midrule
Conditional & $5\times10^{-4}$ & none & & & & \\
Conditional & $1\times10^{-3}$ & $2.5\times10^{-3}$ & $944$ & $935$ & $1$ & $0.0051$\\
Conditional & $2\times10^{-3}$ & $5.0\times10^{-3}$ & $1238$ & $1242$ & $1$ & $0.0038$\\
Conditional & $5\times10^{-3}$ & $1.6\times10^{-2}$ & $1479$ & $1470$ & $2$ & $0.0043$\\
\midrule
Joint & $5\times10^{-4}$ & $1.8\times10^{-3}$ & $795$ & $815$ & $2$ & $0.0077$\\
Joint & $1\times10^{-3}$ & $3.5\times10^{-3}$ & $1099$ & $1095$ & $7$ & $0.0120$\\
Joint & $2\times10^{-3}$ & $6.3\times10^{-3}$ & $1304$ & $1314$ & $4$ & $0.0070$\\
Joint & $5\times10^{-3}$ & $2.0\times10^{-2}$ & $1494$ & $1488$ & $9$ & $0.0105$\\
\bottomrule
\end{tabular}
\end{table}

The degree of dependence of a selected decision rule on the data from which it was derived is also a relevant factor, as this will directly affect the generalisability and robustness of the decision making. 

It is crucial to highlight that the guarantee is only for the training distribution, and a user's configurations may be distributed differently. To test the performance of the frozen rule, we ran a number of shifted population tests, where we set $\tau=2\times10^{-3}$. Restricting the test set to $d>4$, to $P>0.1$, to $q>2.5$ or to spins above $0.6$ gave between zero and one failure among $278$ to $599$ accepted outputs in each case. Secondly, we generated a new ensemble of five hundred and this time the separation values were evenly distributed across the range, and not log-uniformly, with the median separation being increased from $2.3$ to $6.2$. The median mass error for this dataset was doubled at $3.3\times10^{-4}$. In all cases the evaluated bounds exceeded the error. The rule accepted $334$ configurations with one failure, against $83$ per cent accepted in distribution. The rule responds to the shift mainly by declining more outputs. The observed failure rate stayed well below one per cent, although with this sample the confidence limit is $1.4$ per cent, so the one per cent statement is confirmed only for the training distribution.

\subsection{Error bounds for a classical solver}

As discussed earlier, both Propositions~\ref{prop:bound} and \ref{prop:grad} do not involve a network. To demonstrate this, we applied the same evaluation to the spectral reference solver's output. The spectral solution only satisfies the prescribed constraint at the specified collocation points, and in the intermediate regions there is a residual which is computed from the spectral interpolant, including its derivatives. In this work, we solved three different binaries at ten different resolutions. We considered $ n$ collocation points per direction, from $n=10$ to $n=48$, and compared the evaluated bounds with the true errors. To accurately quantify the discrepancies, a high resolution solution (with increased grid size) of $n=72$ was used as a benchmark.

\begin{figure}
\centering
\includegraphics[width=0.9\textwidth]{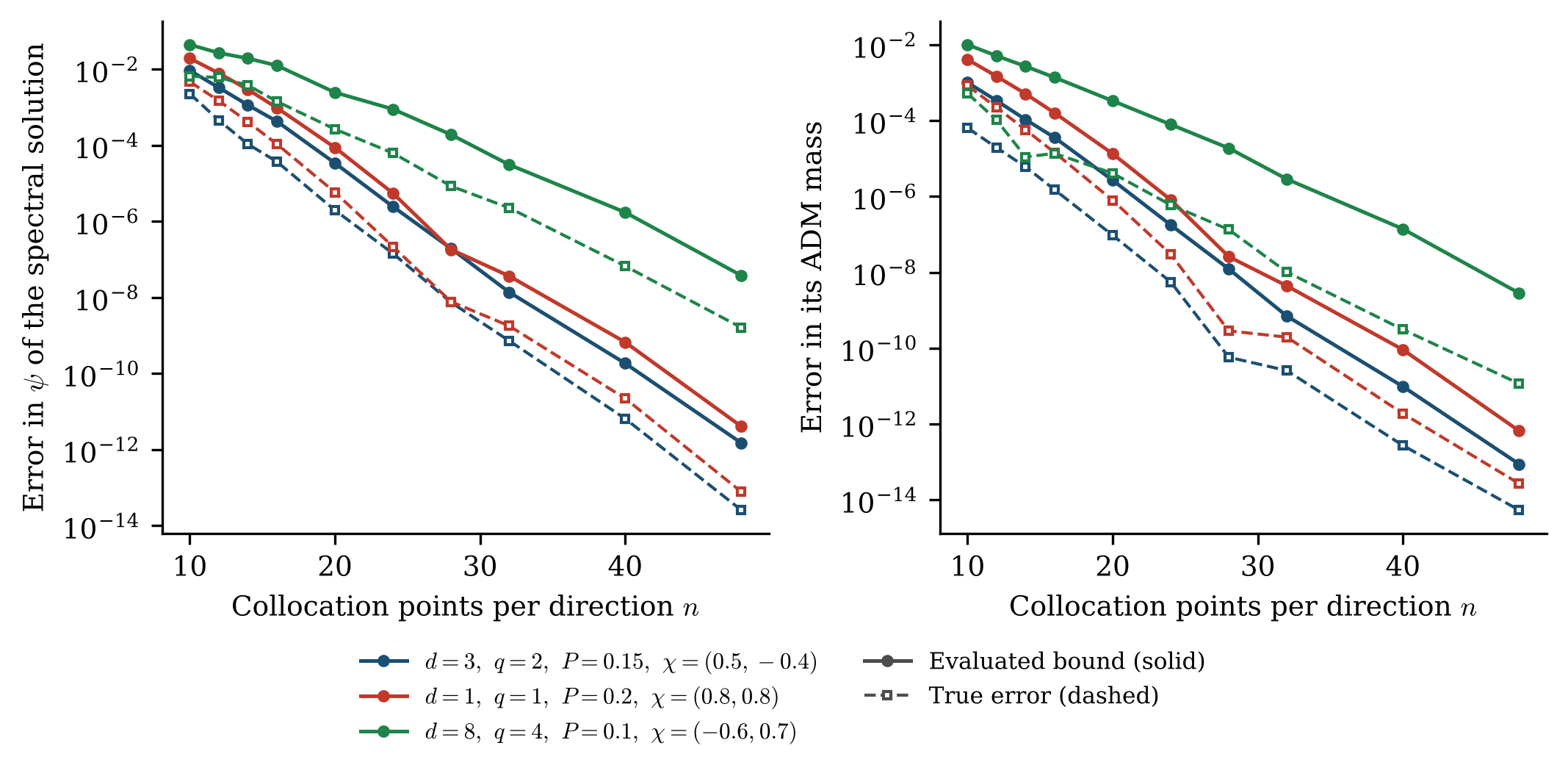}
\caption{The evaluated bounds of Proposition~\ref{prop:bound} applied to a classical spectral solver. Left, the error in the conformal factor of the spectral solution. Right, the error in its ADM mass. In all thirty cases, the evaluated bound lies above the true error.}
\label{fig:spectral}
\end{figure}

As can be seen in the spectral analysis in Figure~\ref{fig:spectral}, in all thirty solver outputs, the evaluated bounds were above the true errors in the conformal factor, ADM mass and the gradient. For the binary system, in the case of $d=3$ and $q=2$, we note that the true error in $\psi$ decreases from $2.3\times10^{-3}$ to $2.6\times10^{-14}$ as one varies the resolution range, and the evaluated bound also decreases from $9.3\times10^{-3}$ to $1.5\times10^{-12}$ in the process. In all thirty outputs, the ratio of the bound to the error in $\psi$ stays between $4$ and $58$, with the smallest ratio being $2.4$ for the gradient. For the widely separated binary system ($d=8$, $q=4$), the solver has a slower convergence trajectory, and as can be seen, the bound tracks this slower convergence equally well. Each evaluation takes between $0.02$ and $0.3$ seconds to complete.

A spectral code normally assesses convergence by checking the difference in the solution at one resolution to that at the next resolution, and this gives its measure of error. This bound on the error from a single solve can be computed at any resolution without having to compute a finer solution for comparison. In principle, the same evaluation applies to the data presented in \cite{zhou2026} and \cite{deceuster2026}, and also to data generated using the TwoPunctures code, provided that we have access to the residuals and the outputs meet the criteria for admissibility. In the case here, we show only one other method of solution, namely our own spectral solver.

\subsection{Apparent horizons, energies and cost}
\label{sec:horizons}

To examine the geometry of the data, we utilise an apparent-horizon finder which solves $\Theta=0$ for a surface $r=h(\theta)$ expanded in Legendre polynomials about a puncture or about the origin \cite{thornburg,gundlach1998}. It returns $r=m/2$ for Schwarzschild data with an expansion of $3\times10^{-16}$. The quality of a horizon finder is tested by the largest separation at which the Brill--Lindquist data have a common horizon, a commonly accepted criterion for testing \cite{jaramillo2011}. For the systems with equal masses, we obtain $d=0.7659$ in the chosen units, or $1.532$ when normalising each hole's bare mass to unity. This value is in line with the results from previous studies of this problem, which found values near $1.53$. For $q=2$ and $q=4$ the critical separations were $0.7388$ and $0.6688$.

\begin{figure}
\centering
\includegraphics[width=\textwidth]{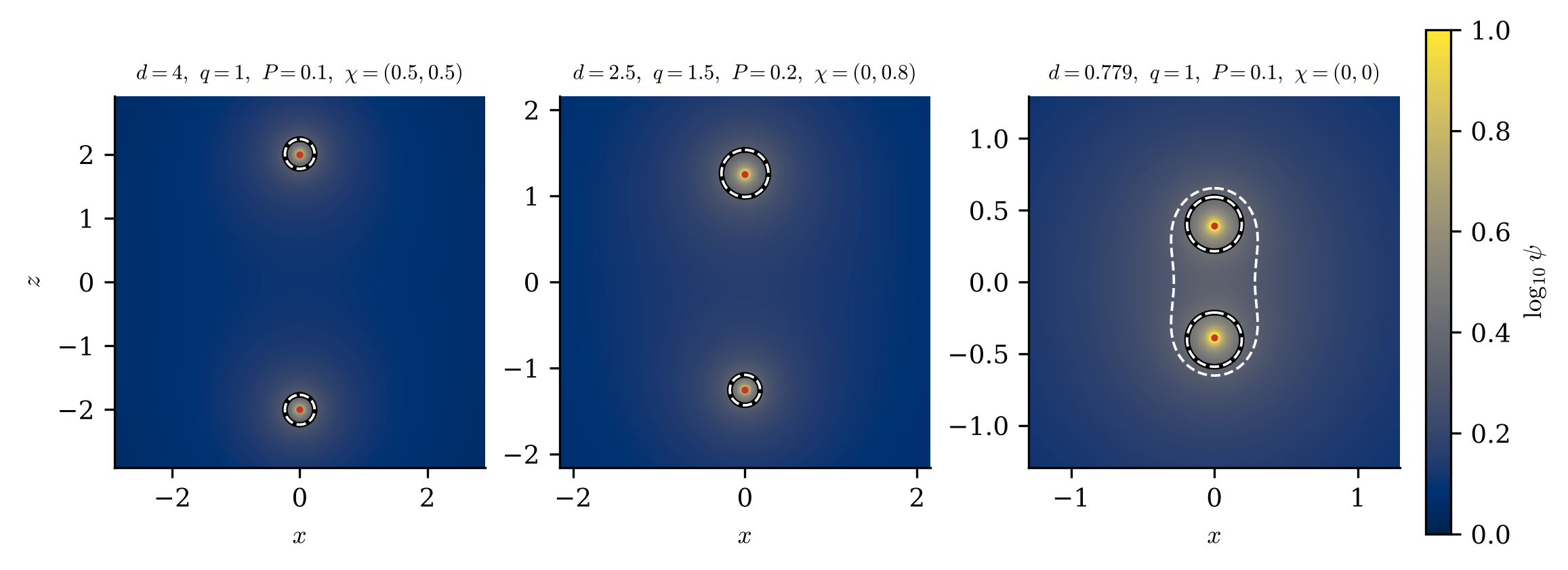}
\caption{Black holes generated by Einstein-Net. Each panel shows the conformal factor in the $x$--$z$ plane on a logarithmic scale with the punctures as dots. The black curves are the apparent horizons found in the reference data and the white dashed curves those found in the network's data. The last panel is at the largest separation at which the network's data contain a common horizon for $P=0.1$.}
\label{fig:horizons}
\end{figure}

From the various horizon configurations shown in Figure~\ref{fig:horizons}, one can see that the network-based and the reference horizon curves are quite similar for the three binary systems. At the scale presented, the agreement between both of these curves is striking. In the third panel of this figure, where the inward momentum was $P=0.1$ at the largest separation at which the network data had a common horizon, all three marginally trapped surfaces are visible. As can be seen from Table~\ref{tab:critical}, increasing the inward momentum results in an increase in the critical separation. The network predictions are also similar to their references, with differences of up to $0.003$ for all the parameters tested. Note that the comparison presented here is purely empirical and is independent of the bounds.

\begin{table}
\centering
\caption{The largest separation at which a common horizon exists for equal masses without spin, as a function of the inward momentum. This sweep used a step of $10^{-3}$ in the separation, which accounts for the small difference from the Brill--Lindquist value at $P=0$ quoted in the text.}
\label{tab:critical}
\begin{tabular}{ccc}
\toprule
Inward momentum $P$ & Reference & Einstein-Net\\
\midrule
$0$ & $0.764$ & $0.764$\\
$0.1$ & $0.778$ & $0.779$\\
$0.2$ & $0.793$ & $0.795$\\
\bottomrule
\end{tabular}
\end{table}

To test Corollary~\ref{cor:horizon}, we have computed the horizons for a sample of four binary systems. From the network data, we found the two individual horizons and evaluated those same coordinate surfaces in the reference data (as in Table~\ref{tab:horizons}). This gives eight different cases, and in each case, we observe that the expansion of the network surface in the reference data stayed below the evaluated bound specified by Eq.~\eqref{eq:thetabound}. Furthermore, the area of the network surface, as computed using the exact metric, fell within the computationally determined enclosure. Note that this enclosure is for the area of the network surface but not the area of the exact apparent horizon.

To appreciate the relative importance of each of the above propositions, the table provides a quantitative assessment of how each of the above propositions fits into the broader picture. Without Proposition~\ref{prop:grad}, there would be no bound on the expansion as the last term in Eq.~\eqref{eq:thetabound} cannot be controlled by the field bound. With it, that term accounts for between $11$ and $23$ per cent of the evaluated bound, and the three terms that need only Proposition~\ref{prop:bound} account for the rest. The area enclosure requires only the field bound. The evaluated expansion bound is conservative when compared to the actual expansion, being $18$ to $57$ times larger. The relative widths of area enclosures are between four and six per cent. The evaluated bound $\hat G$ is within an order of magnitude of the actual gradient error on the horizons, with the bulk of the conservatism contributed by the field terms. The conservative estimate under consideration is primarily driven by the product of the horizon value of $\hat\Nc$ and the large quantity $12|\hat s^i\partial_i\psiN|\psi_\star^{-4}$. A decrease in the residual near the punctures would directly tighten the estimates, as each term in the expression is a linear function of the residual.

\begin{table}
\centering
\caption{The horizons of the network's data evaluated in the reference data. For each hole, the table gives the Christodoulou mass from the network and from the reference, the largest expansion of the network's surface in the reference data, its evaluated bound from Eq.~\eqref{eq:thetabound}, the share of that bound due to the gradient term, and the area of the surface in the reference data with its evaluated enclosure.}
\label{tab:horizons}
\small
\begin{tabular}{lcccccccc}
\toprule
$(d,q,P,\chi_1,\chi_2)$ & Hole & $M_H$ net & $M_H$ ref & $\max|\Theta|$ & Bound & Share (\%) & Area & Enclosure\\
\midrule
$(4,1,0.1,0.5,0.5)$ & 1 & $0.57325$ & $0.57087$ & $3.7\times10^{-3}$ & $6.8\times10^{-2}$ & $19$ & $15.755$ & $[15.531,\,16.270]$\\
 & 2 & $0.57233$ & $0.57087$ & $3.2\times10^{-3}$ & $5.6\times10^{-2}$ & $16$ & $15.755$ & $[15.535,\,16.154]$\\
$(6,2,0.15,0.6,-0.4)$ & 1 & $0.76279$ & $0.76076$ & $1.7\times10^{-3}$ & $6.0\times10^{-2}$ & $20$ & $27.456$ & $[26.900,\,28.356]$\\
 & 2 & $0.37574$ & $0.37513$ & $3.6\times10^{-3}$ & $9.2\times10^{-2}$ & $13$ & $6.892$ & $[6.770,\,7.064]$\\
$(8,4,0.1,-0.7,0.3)$ & 1 & $0.92817$ & $0.92597$ & $2.3\times10^{-3}$ & $6.1\times10^{-2}$ & $22$ & $39.923$ & $[38.892,\,41.430]$\\
 & 2 & $0.22152$ & $0.22116$ & $7.4\times10^{-3}$ & $2.0\times10^{-1}$ & $11$ & $2.421$ & $[2.364,\,2.496]$\\
$(2.5,1.5,0.2,0,0.8)$ & 1 & $0.66108$ & $0.66030$ & $2.3\times10^{-3}$ & $6.2\times10^{-2}$ & $15$ & $21.915$ & $[21.419,\,22.526]$\\
 & 2 & $0.51015$ & $0.50928$ & $2.0\times10^{-3}$ & $1.1\times10^{-1}$ & $23$ & $12.188$ & $[11.871,\,12.609]$\\
\bottomrule
\end{tabular}
\end{table}

The horizon masses from both datasets differ by up to $2.4\times10^{-3}$. This sets what can and cannot be said about energies. In the case of binary simulations, energies are of great importance, and we quantify this difference. Table~\ref{tab:energy} gives the energy difference $E=\MADM-M_{H1}-M_{H2}$ for the four binaries, which for a binary at rest is its binding energy. The network's value is in error by between $2\times10^{-3}$ and $5\times10^{-3}$. That is three per cent of $E$ for the closest pair and three quarters of $E$ for the pair at $d=8$, where $E$ itself is only $-0.006$. A determination of $E$ to one per cent would need errors smaller than those achieved by factors of between $3$ and $76$. The major source of error here is not the ADM mass itself, but the horizon masses which are directly related to the accuracy of the numerical network near the punctures. Here, the evaluated bounds are a further order of magnitude away. An area enclosure of five per cent would correspond to about one per cent in each horizon mass. The present work supports error statements for the field, the mass, the gradient and fixed surfaces. It does not yet support error statements for binding energies, or any other quantity derived from an evolution.

\begin{table}
\centering
\caption{The energy difference $E=\MADM-M_{H1}-M_{H2}$ from the reference and from the network, its error, the error as a percentage of $E$, and the error that a one per cent determination would require.}
\label{tab:energy}
\begin{tabular}{lccccc}
\toprule
$(d,q,P,\chi_1,\chi_2)$ & $E$ reference & $E$ network & Error & Per cent of $E$ & Needed for one per cent\\
\midrule
$(4,1,0.1,0.5,0.5)$ & $-0.0636$ & $-0.0685$ & $5.0\times10^{-3}$ & $8$ & $6.4\times10^{-4}$\\
$(6,2,0.15,0.6,-0.4)$ & $-0.0189$ & $-0.0229$ & $4.0\times10^{-3}$ & $21$ & $1.9\times10^{-4}$\\
$(8,4,0.1,-0.7,0.3)$ & $-0.0058$ & $-0.0102$ & $4.4\times10^{-3}$ & $76$ & $5.8\times10^{-5}$\\
$(2.5,1.5,0.2,0,0.8)$ & $-0.0900$ & $-0.0923$ & $2.3\times10^{-3}$ & $3$ & $9.0\times10^{-4}$\\
\bottomrule
\end{tabular}
\end{table}

On a single CPU core, the time it takes to compute the conformal factor on a $64^3$ grid is $1.0$ second. In comparison, the fixed-point iteration used to compute the mass takes $0.04$ seconds, while the three bounds together take $0.13$ seconds to evaluate, and both individual horizons taken together require $0.5$ seconds. The total time it takes to generate the entire dataset, including the masses, bounds, and horizons, is quite short, below two seconds. The bounding techniques are computationally efficient because they use analytic azimuthal integrals instead of numerical integration. The network does not provide an advantage in terms of runtime. At the resolution used for the test sets, the axisymmetric spectral solver is computationally efficient with a processing time of $0.14$ seconds. It is also many orders of magnitude more accurate than the network. In this family, the classical solver is both faster and more accurate. The case for the network is that it gives a single model able to describe a five-parameter family, with the output being defined at every point without recourse to a grid. Additionally, the network gives an error statement for each output. Whether the network can also compete with its classical counterpart in terms of cost can only be settled in three dimensions.

\section{Discussion and conclusions}
\label{sec:conc}

We provide explicit bounds that translate the Hamiltonian residual of an approximate puncture solution into limits on its error in the conformal factor, ADM mass, and gradient. We introduce Einstein-Net, a novel neural network architecture for two black holes which carries these bounds. The bounds in question are a set of theorems that hold for a stated class of approximate solutions regardless of the number of Bowen--York punctures used. The numerical values presented are obtained by quadrature, and on $1\,500$ independent head-on configurations. 

Unlike existing parametric generators of binary initial data, our contribution is of a different kind. The network proposed by Zhou et al.\ \cite{zhou2026} and the differentiable model presented by De Ceuster and Li \cite{deceuster2026} are generators. The latter has more accurate results compared to our implementation. Here we provide a statement of the distance to the exact solution. Given the mild nature of the requirements of Propositions~\ref{prop:bound} and \ref{prop:grad}, namely, having access to the residual and the admissibility conditions, this statement in principle may be attached to either of the generators. In this paper, the demonstration on a second solver is limited to our in-house spectral code. In contrast to the finite element estimators proposed in \cite{aksoylu2008}, the current bounds have three main advantages. They are pointwise. They also possess explicit constants. They are also independent of the discretisation. However these advantages come at the cost of a restriction to conformally flat puncture data on maximal slices.

There are a number of limitations. The first concerns the status of the numbers. The evaluated bounds are quadrature approximations of the exact bounds and not enclosures. It is crucial to be aware of the fact that these are numerical values and not analytical. In the manufactured tests of Appendix~\ref{app:num} the evaluated integrals lie predominantly above the exact values, by up to $16$ per cent for the gradient kernel at the default rule, with small underestimates of at most three parts in $10^{5}$ at that rule and about one part in a thousand at the coarsest. The results from the refinement analysis in Section~\ref{sec:bounds} show that the typical change in the evaluated gradient bounds is of one to two per cent. However, local differences which occur at isolated points near quadrature nodes may be more pronounced, with such local changes reaching up to a third. These results support the reliability of our estimators. However, to obtain a guaranteed numerical bound for an individual output, one would need to use interval arithmetic along with a verified bound on the residual between the nodes. The second concern is about the tail of the error distribution. Twelve per cent of the test configurations had a mass error greater than $10^{-3}$. The bulk of them are at large separation and high momentum. This part of the configurations was not removed by increasing the training length. The acceptance rule deals with this tail by declining those outputs, but this comes at a cost, as only about six in ten configurations are accepted at a $10^{-3}$ tolerance.

The third limitation, the most important for applications, concerns which quantities are bounded. In contrast to the conformal factor, ADM mass, gradient, expansion and area of a fixed surface, which all have bounds, the more important quantities for driving the simulations, such as the binding energy of a quasi-circular sequence and the phase of a waveform, do not. As discussed in Section~\ref{sec:horizons}, the energy difference $\MADM-M_{H1}-M_{H2}$ is in error by a few parts in a thousand (or between a few per cent and three quarters of its value) across the various configurations we have examined. For a one per cent determination at a separation of eight, one would need mass errors near $6\times10^{-5}$, which is roughly a seventy-five-fold improvement on the current accuracy at that separation. This bottleneck consists of two parts, namely the true error of the network near the punctures from which the horizon masses are determined and the conservatism of the evaluated bounds on a horizon surface where the area enclosure has a width of about five per cent. Corollary~\ref{cor:horizon} concerns a fixed surface and does not establish the existence of an exact horizon nearby. Closing that gap through the stability operator of the horizon represents the most interesting of the theoretical problems we have come across in this work.

Given the axial symmetry in the head-on problem, a spectral solver is hard to beat. However, for astrophysically interesting configurations such as orbiting binaries, we must move to three dimensions, where the propositions already apply, and our proposed superposition prior does not depend on the orientation of the momenta. To improve our model, we need to train and test in three dimensions against a corresponding three-dimensional reference solution, and to ensure the accuracy we achieve near the punctures meets the requirements of accurate binding energies. We must also evaluate the bounds on the outputs of other generators, which is the subject of our ongoing work.

\section*{Data and code availability}
The library, trained weights, reference solver, test and calibration sets and the executed notebook for this paper are available at \url{https://github.com/ugail/Einstein-Net}.

\appendix

\section{Proofs of the bounds}
\label{app:proof}

Let $\psiN$ be admissible in the sense of Section~\ref{sec:cert}. The singular terms of Eq.~\eqref{eq:admissible} cancel in $e=\psiN-\psi=w-1-u$, which is therefore bounded near each puncture and tends to zero at infinity. Away from the punctures $e$ is twice continuously differentiable and satisfies Eq.~\eqref{eq:error}. Near a puncture $\bar V$ is bounded, because $\Asq$ is of order $r_a^{-6}$ while $\bar\psi^{-8}$ is of order $r_a^{8}$, and $R$ grows no faster than $1/r_a$ by assumption. The right-hand side $F=R-\bar Ve$ of $\Delta e=F$ thus belongs to $L^p$ near each puncture for every $p<3$, and a bounded solution of such an equation in a punctured ball extends to a solution in the whole ball. In terms of the error analysis, the punctures are therefore removable singularities of the error equation.

For Proposition~\ref{prop:bound}, the Newton potential $\Nc$ of $|R|$ is nonnegative, satisfies $\Delta \Nc=-|R|$ and tends to zero at infinity under the assumed decay. The function $\Nc-e$ therefore satisfies $(\Delta+\bar V)(\Nc-e)=-|R|-R+\bar V\Nc\le0$. The weak maximum principle \cite{gilbarg} on successively larger balls gives $e\le \Nc$, and the same argument applied to $-e$ gives Eq.~\eqref{eq:sup}. Next, the regular part $u$ of the exact solution is bounded, vanishes at infinity and satisfies $\Delta u=-\frac18\Asq\psi^{-7}\le0$, so the minimum principle gives $u\ge0$, i.e., $\psi\ge\psi_{\mathrm{BL}}$. Together with $\psi\ge\psiN-\Nc$ this yields $\psi\ge\max\{\psiN-\Nc,\psi_{\mathrm{BL}}\}$, and since $\bar\psi$ lies between $\psi$ and $\psiN$ we obtain $\bar\psi\ge\psi_\star$ with $\psi_\star$ as in Eq.~\eqref{eq:psistar}. Hence $|\bar V|\le\frac78\Asq\psi_\star^{-8}$ at every point. Integrating the error equation over the slice, the flux through a small sphere about each puncture vanishes because $e$ is bounded there, and the flux at infinity is $-2\pi(M_N-\MADM)$. Thus $-2\pi(M_N-\MADM)=\int(R-\bar Ve)\,\dd V$, and taking absolute values with $|e|\le \Nc$ gives Eq.~\eqref{eq:massbound}.

For Proposition~\ref{prop:grad}, the decay of $R$ and the bound $|\bar Ve|\le\frac78\Asq\psi_\star^{-8}\Nc$ make $F$ integrable at infinity, and $e$ is the unique bounded solution of $\Delta e=F$ that vanishes there. It is therefore the Newton potential\begin{equation}
e(x)=-\frac{1}{4\pi}\int\frac{F(y)}{|x-y|}\,\dd y.
\end{equation}Let $x$ be a point other than a puncture near which the residual $R$, and hence $F$, is bounded. The kernel $|x-y|^{-2}$ can be integrated against the measure $|F|$ in a neighbourhood of $x$ due to its local integrability. It is also integrable near each puncture, where $|F|$ is at most of order $1/r_a$ and $|x-y|$ is bounded away from zero. Differentiation under the integral is therefore permitted and gives\begin{equation}
\nabla e(x)=\frac{1}{4\pi}\int F(y)\,\frac{x-y}{|x-y|^{3}}\,\dd y,\qquad\text{and hence}\qquad|\nabla e(x)|\le\frac{1}{4\pi}\int\frac{|F(y)|}{|x-y|^{2}}\,\dd y.
\end{equation}Inserting $|F|\le|R|+\frac78\Asq\psi_\star^{-8}\Nc$ gives Eq.~\eqref{eq:grad}. As $G$ diverges logarithmically at a point where the residual grows as $1/|x-y|$, the proposition is stated only for regions where the residual is bounded.

For Corollary~\ref{cor:horizon}, write the expansion of Eq.~\eqref{eq:theta} as $\Theta=\psi^{-2}\partial_i\hat s^i+4\psi^{-3}\hat s^i\partial_i\psi+\psi^{-6}\tilde A_{ij}\hat s^i\hat s^j$. The surface and the associated normal vector are identical in both data sets, as is the tensor $\tilde A_{ij}$. The differences between the two data sets are therefore only due to the function $\psi$ and its gradient. By the mean value theorem $|\psi^{-k}-\psiN^{-k}|\le k\,\psi_\star^{-k-1}\Nc$ for $k>0$, since both conformal factors are at least $\psi_\star$. This gives the first and third terms of Eq.~\eqref{eq:thetabound}. For the terms that contain the gradient,\begin{equation}
\big|\psi^{-3}\hat s^i\partial_i\psi-\psiN^{-3}\hat s^i\partial_i\psiN\big|\le\big|\psi^{-3}-\psiN^{-3}\big|\,\big|\hat s^i\partial_i\psiN\big|+\psi^{-3}\big|\hat s^i\partial_i e\big|\le\frac{3\Nc}{\psi_\star^{4}}\big|\hat s^i\partial_i\psiN\big|+\frac{G}{\psi_\star^{3}}.
\end{equation}The area statement follows from $\max\{\psiN-\Nc,\psi_{\mathrm{BL}}\}\le\psi\le\psiN+\Nc$ and the fact that the physical area element is $\psi^4$ times the flat one.

\section{The reference solver}
\label{app:ref}

The reference solver utilises prolate spheroidal coordinates with the punctures at the foci, $z+i\varpi=b\cosh(\xi+i\eta)$ with $b=d/2$, where $\varpi$ is the distance from the axis. The radial coordinate is compactified by $A=\tanh(\xi/2)$, so that $A=1$ is spatial infinity, and $\eta\in[0,\pi]$ runs from one puncture to the other. This is the meridional section of the coordinate system of \cite{ansorg}. The map is conformal in the meridional plane, and hence\begin{equation}
r_1r_2\,\Delta u=a^2\Big(u_{AA}+\frac{u_A}{A}\Big)+u_{\eta\eta}+\cot\eta\,u_\eta,\qquad a=\frac{1-A^2}{2}.
\end{equation}The correction $u$ is even in $A$, and it is also even in $\eta$ about both ends. We therefore expand it in even Chebyshev polynomials $T_{2k}(A)$ and cosines $\cos k\eta$, collocate the Hamiltonian constraint on an $n\times n$ grid, impose $u=0$ at $A=1$, and solve by Newton iteration with a dense Jacobian. The ADM mass can be derived in two ways. Firstly, from the expression $\MADM=m_1+m_2-2b\,u_A$, at $A=1$. Secondly, and independently, it follows from Gauss's law. The spectral solution has the form of Eq.~\eqref{eq:admissible} with a bounded regular part, and is therefore admissible in the sense of Section~\ref{sec:cert}.

When the separation between the foci is much larger than the associated masses, the holes in question are mainly localised in the vicinity of each of the foci. Hence, when a uniform grid is used to model such systems, a poor resolution of the holes occurs. We therefore introduce two analytic stretchings, $A=\sinh(\kappa s)/\sinh\kappa$ and $\eta=t-\frac{\alpha}{2}\sin2t$, and apply the basis in the variables $s$ and $t$. Both maps are odd about their respective symmetry points, which maintains the parity of the underlying basis. The parameters are chosen so that the grid spacing at the foci is reduced by the factor $\sqrt{2m_2/b}/1.2$, limited to the interval $[0.12,1]$. The effect is considerable. At $d=12$ and $q=4$, application of the stretching at $n=36$ results in a decrease in the mass error from $9\times10^{-4}$ to $6\times10^{-9}$.

Table~\ref{tab:ref} shows the convergence of the mass at three points within the training box. The error is compared at the resolution $n=36$, which was used for both the test and the calibration set. The error is less than $10^{-8}$ in each case. The convergence of the mass does not establish that the derivative (the gradient) has converged. So we compared the gradient of the reference solution at $n=36$ and $n=56$. There are sixteen configurations in this study. The maximum difference we have measured is $5\times10^{-5}$ at a separation of eleven. In comparison, the gradient errors of the network at the same points were of the order $10^{-1}$. This suggests the reference gradient is converged to more than three orders of magnitude below the quantity it is used to measure. When the second hole was removed, the solver produced results of $M-m=1.5613\times10^{-3}$ at $P=0.05\,m$ and $9.980\times10^{-4}$ at $S=0.05\,m^2$. Discrepancies from the leading order values of $1.5625\times10^{-3}$ and $1.0000\times10^{-3}$ are anticipated and are consistent with the expected quartic corrections.

\begin{table}
\centering
\caption{Convergence of the ADM mass of the reference solver. The error is measured against the solve at $n=64$.}
\label{tab:ref}
\begin{tabular}{ccccccccc}
\toprule
$d$ & $q$ & $P$ & $\chi_1$ & $\chi_2$ & $n=24$ & $n=36$ & $n=48$ & $\MADM$ at $n=64$\\
\midrule
$3$ & $2$ & $0.15$ & $0.5$ & $-0.4$ & $5.5\times10^{-9}$ & $3.9\times10^{-12}$ & $3.0\times10^{-14}$ & $1.0799559841$\\
$0.5$ & $4$ & $0.2$ & $0.8$ & $-0.8$ & $1.4\times10^{-7}$ & $1.2\times10^{-10}$ & $1.6\times10^{-13}$ & $1.1047723381$\\
$12$ & $4$ & $0.2$ & $0.8$ & $0.8$ & $2.6\times10^{-6}$ & $6.0\times10^{-9}$ & $2.5\times10^{-11}$ & $1.2549176493$\\
\bottomrule
\end{tabular}
\end{table}

\section{Numerical details and verification of the evaluated bounds}
\label{app:num}

The Gauss-law integral of Eq.~\eqref{eq:fixedpoint} is evaluated with a Gauss--Legendre product rule in $(A,\eta)$, with $64\times40$ nodes for the reported masses and $40\times24$ for the least-squares fit of the starting value during training. The polynomial $p$ consists of the monomials of degree one and two in the five quantities of Eq.~\eqref{eq:mu}, multiplied by Chebyshev polynomials up to degree five in a scaled logarithm of the separation and up to degree three in $m_1$, giving $20\times6\times4=480$ coefficients. The leading order integral $E_0$, which is used in the training objective, is precomputed. A large pool of twenty thousand different parameter sets is first generated. From this, each batch is drawn.

The evaluated bounds $\hat\Nc$, $\hat B_M$ and $\hat G$ use the same type of rule. After the azimuthal integrals are done in closed form, the kernels in the meridional plane are singular for the potential and the gradient. The potential has a logarithmic singularity, whereas the gradient has a $1/\delta$ singularity, with $\delta$ being the meridional distance. At a node, the contribution of its own cell is replaced by the rearrangement bound, i.e., the integral of $|x-y|^{-1}$ over a set of volume $w$ is at most $2\pi a^2$ and that of $|x-y|^{-2}$ is at most $4\pi a$ with $a=(3w/4\pi)^{1/3}$. At non-node field points, a ring closer than its own meridional cell size is evaluated at that distance. The contribution from the nearest cell is the same rearrangement term. To test the performance of both kernels, we evaluated them on a specific computational task, namely, the evaluation of the potential and the gradient-type integral of the density function $e^{-|y|^2}$. This is a well-known problem for which exact analytical solutions exist or can be computed efficiently using one-dimensional quadrature methods. The result is displayed in Table~\ref{tab:kernel}. This result can be summarised as follows. At the default rule, the computed potential was below its exact value by at most one part in $10^{7}$, while it was overestimated by no more than $3.4$ per cent. The gradient-type integral was below the exact value by at most three parts in $10^{5}$, at nodes, and exceeded it by at most $16$ per cent. In all the above, the evaluation lies predominantly on the high side, especially for the more singular kernel. The results are not strictly one-sided.

\begin{table}
\centering
\caption{The evaluated kernels on a manufactured Gaussian density, as the smallest and largest relative deviation from the exact value over the points tested. Negative values mean that the evaluated integral lies below the exact one.}
\label{tab:kernel}
\begin{tabular}{lcccc}
\toprule
 & \multicolumn{2}{c}{Potential, kernel $|x-y|^{-1}$} & \multicolumn{2}{c}{Gradient type, kernel $|x-y|^{-2}$}\\
Rule and points & Smallest & Largest & Smallest & Largest\\
\midrule
$48\times30$, at nodes & $-1.3\times10^{-7}$ & $+0.035$ & $-1.1\times10^{-4}$ & $+0.20$\\
$64\times40$, at nodes & $-1\times10^{-8}$ & $+0.026$ & $-3.3\times10^{-5}$ & $+0.16$\\
$96\times60$, at nodes & $-5\times10^{-10}$ & $+0.016$ & $-6.4\times10^{-6}$ & $+0.13$\\
$48\times30$, off nodes & $-3.8\times10^{-6}$ & $+0.050$ & $-1.2\times10^{-3}$ & $+0.17$\\
$64\times40$, off nodes & $+1.2\times10^{-5}$ & $+0.034$ & $+2.3\times10^{-5}$ & $+0.14$\\
$96\times60$, off nodes & $+1.1\times10^{-5}$ & $+0.021$ & $+7.4\times10^{-5}$ & $+0.11$\\
\bottomrule
\end{tabular}
\end{table}

In Table~\ref{tab:quad}, we compare the evaluated bounds on the field and the mass for the three different resolutions in five different configurations. Between the default and the finest rule, the bound on the field changes by at most $1.0$ per cent and the mass bound by at most $0.2$ per cent. The investigation of the gradient bound, discussed in Section~\ref{sec:bounds}, includes the corresponding comparison at independent points.

\begin{table}
\centering
\caption{The evaluated bounds of Proposition~\ref{prop:bound} at three quadrature resolutions, given as the number of nodes in $A$ and in $\eta$. The default is the middle rule.}
\label{tab:quad}
\small
\begin{tabular}{ccccccccccc}
\toprule
 & & & & & \multicolumn{3}{c}{$\sup\hat\Nc$ $(\times10^{-2})$} & \multicolumn{3}{c}{$\hat B_M$ $(\times10^{-3})$}\\
$d$ & $q$ & $P$ & $\chi_1$ & $\chi_2$ & $32\times20$ & $64\times40$ & $96\times60$ & $32\times20$ & $64\times40$ & $96\times60$\\
\midrule
$3$ & $2$ & $0.15$ & $0.5$ & $-0.4$ & $0.998$ & $1.000$ & $1.003$ & $2.240$ & $2.213$ & $2.211$\\
$1$ & $1$ & $0.2$ & $0.8$ & $0.8$ & $2.471$ & $2.453$ & $2.456$ & $6.375$ & $6.299$ & $6.287$\\
$8$ & $4$ & $0.1$ & $-0.6$ & $0.7$ & $2.783$ & $2.670$ & $2.697$ & $9.964$ & $9.128$ & $9.146$\\
$0.6$ & $3$ & $0.2$ & $0.8$ & $-0.8$ & $2.417$ & $2.423$ & $2.426$ & $5.232$ & $5.207$ & $5.196$\\
$12$ & $1$ & $0.05$ & $0.3$ & $0.8$ & $2.861$ & $2.995$ & $3.012$ & $9.770$ & $9.374$ & $9.370$\\
\bottomrule
\end{tabular}
\end{table}

The horizon finder represents the surface by sixteen Legendre modes and forty-eight Gauss--Legendre nodes for an individual horizon, and by forty-eight modes and $128$ nodes for a common horizon, and solves for the coefficients by the Levenberg--Marquardt method. The flat normal and its divergence are written in closed form from $h$ and its first two derivatives. The critical separation is obtained by marching outwards. Starting from a separation where the common horizon exists, at each step we use the current solution as an initial guess for the next step, and we halve the step size whenever the finder fails. For the Brill--Lindquist values, the final step was $2\times10^{-4}$, and with $48$ and $64$ modes the equal-mass result agreed to four decimal places.


\begin{thebibliography}{99}

\bibitem{adm}
Arnowitt, R., Deser, S., Misner, C. W. (2008). Republication of: The dynamics of general relativity. \textit{General Relativity and Gravitation}, 40, 1997--2027. \url{https://doi.org/10.1007/s10714-008-0661-1}

\bibitem{york1971}
York, J. W. (1971). Gravitational degrees of freedom and the initial-value problem. \textit{Physical Review Letters}, 26, 1656--1658. \url{https://doi.org/10.1103/PhysRevLett.26.1656}

\bibitem{york1972}
York, J. W. (1972). Role of conformal three-geometry in the dynamics of gravitation. \textit{Physical Review Letters}, 28, 1082--1085. \url{https://doi.org/10.1103/PhysRevLett.28.1082}

\bibitem{cook2000}
Cook, G. B. (2000). Initial data for numerical relativity. \textit{Living Reviews in Relativity}, 3, 5. \url{https://doi.org/10.12942/lrr-2000-5}

\bibitem{bowenyork}
Bowen, J. M., York, J. W. (1980). Time-asymmetric initial data for black holes and black-hole collisions. \textit{Physical Review D}, 21, 2047--2056. \url{https://doi.org/10.1103/PhysRevD.21.2047}

\bibitem{brandt}
Brandt, S., Br\"ugmann, B. (1997). A simple construction of initial data for multiple black holes. \textit{Physical Review Letters}, 78, 3606--3609. \url{https://doi.org/10.1103/PhysRevLett.78.3606}

\bibitem{campanelli2006}
Campanelli, M., Lousto, C. O., Marronetti, P., Zlochower, Y. (2006). Accurate evolutions of orbiting black-hole binaries without excision. \textit{Physical Review Letters}, 96, 111101. \url{https://doi.org/10.1103/PhysRevLett.96.111101}

\bibitem{baker2006}
Baker, J. G., Centrella, J., Choi, D.-I., Koppitz, M., van Meter, J. (2006). Gravitational-wave extraction from an inspiraling configuration of merging black holes. \textit{Physical Review Letters}, 96, 111102. \url{https://doi.org/10.1103/PhysRevLett.96.111102}

\bibitem{ansorg}
Ansorg, M., Br\"ugmann, B., Tichy, W. (2004). Single-domain spectral method for black hole puncture data. \textit{Physical Review D}, 70, 064011. \url{https://doi.org/10.1103/PhysRevD.70.064011}

\bibitem{raissi}
Raissi, M., Perdikaris, P., Karniadakis, G. E. (2019). Physics-informed neural networks: A deep learning framework for solving forward and inverse problems involving nonlinear partial differential equations. \textit{Journal of Computational Physics}, 378, 686--707. \url{https://doi.org/10.1016/j.jcp.2018.10.045}

\bibitem{karniadakis}
Karniadakis, G. E., Kevrekidis, I. G., Lu, L., Perdikaris, P., Wang, S., Yang, L. (2021). Physics-informed machine learning. \textit{Nature Reviews Physics}, 3, 422--440. \url{https://doi.org/10.1038/s42254-021-00314-5}

\bibitem{zhou2026}
Zhou, Y.-C., Ma, H., Cao, Z., Wu, T., Jin, H.-B., Feng, X., Huang, S., Zhao, Z.-C., Wu, Y.-L. (2026). Solving Hamiltonian constraint equation with physics-informed neural networks. \textit{arXiv preprint}, arXiv:2607.06002. \url{https://doi.org/10.48550/arXiv.2607.06002}

\bibitem{deceuster2026}
De Ceuster, F., Li, T. G.-F. (2026). A differentiable parametric model of binary-black-hole initial data: I. Conformally flat Bowen-York punctures. \textit{arXiv preprint}, arXiv:2609.10173. \url{https://doi.org/10.48550/arXiv.2609.10173}

\bibitem{ugail2026einstein}
Ugail, H. (2026). Einstein-Net: Modelling black holes using error-bounded neural networks. Preprint, November 2026. \url{https://github.com/ugail/Einstein-Net}

\bibitem{ugail2026weyl}
Ugail, H. (2026). Reliable Weyl diagnostics for an inhomogeneous universe in numerical relativity. \textit{arXiv preprint}, arXiv:2608.06383. \url{https://doi.org/10.48550/arXiv.2608.06383}

\bibitem{aksoylu2008}
Aksoylu, B., Bernstein, D., Bond, S., Holst, M. (2008). Generating initial data in general relativity using adaptive finite element methods. \textit{arXiv preprint}, arXiv:0801.3142. \url{https://doi.org/10.48550/arXiv.0801.3142}

\bibitem{gilbarg}
Gilbarg, D., Trudinger, N. S. (2001). \textit{Elliptic Partial Differential Equations of Second Order}. Springer, Berlin. \url{https://doi.org/10.1007/978-3-642-61798-0}

\bibitem{lagaris}
Lagaris, I. E., Likas, A., Fotiadis, D. I. (1998). Artificial neural networks for solving ordinary and partial differential equations. \textit{IEEE Transactions on Neural Networks}, 9, 987--1000. \url{https://doi.org/10.1109/72.712178}

\bibitem{lu2021}
Lu, L., Pestourie, R., Yao, W., Wang, Z., Verdugo, F., Johnson, S. G. (2021). Physics-informed neural networks with hard constraints for inverse design. \textit{SIAM Journal on Scientific Computing}, 43, B1105--B1132. \url{https://doi.org/10.1137/21M1397908}

\bibitem{baumgarte}
Baumgarte, T. W., Shapiro, S. L. (2010). \textit{Numerical Relativity: Solving Einstein's Equations on the Computer}. Cambridge University Press. \url{https://doi.org/10.1017/CBO9781139193344}

\bibitem{alcubierre}
Alcubierre, M. (2008). \textit{Introduction to 3+1 Numerical Relativity}. Oxford University Press. \url{https://doi.org/10.1093/acprof:oso/9780199205677.001.0001}

\bibitem{brilllindquist}
Brill, D. R., Lindquist, R. W. (1963). Interaction energy in geometrostatics. \textit{Physical Review}, 131, 471--476. \url{https://doi.org/10.1103/PhysRev.131.471}

\bibitem{thornburg}
Thornburg, J. (2007). Event and apparent horizon finders for 3+1 numerical relativity. \textit{Living Reviews in Relativity}, 10, 3. \url{https://doi.org/10.12942/lrr-2007-3}

\bibitem{krishnan}
Ashtekar, A., Krishnan, B. (2004). Isolated and dynamical horizons and their applications. \textit{Living Reviews in Relativity}, 7, 10. \url{https://doi.org/10.12942/lrr-2004-10}

\bibitem{christodoulou}
Christodoulou, D. (1970). Reversible and irreversible transformations in black-hole physics. \textit{Physical Review Letters}, 25, 1596--1597. \url{https://doi.org/10.1103/PhysRevLett.25.1596}

\bibitem{ugail2026access}
Ugail, H., Howard, N. (2026). A channel-level diagnostic for symmetry breaking in noisy equivariant quantum neural networks. \textit{IEEE Access}, 14, 95152--95167. \url{https://doi.org/10.1109/ACCESS.2026.3706394}

\bibitem{kingma}
Kingma, D. P., Ba, J. (2015). Adam: A method for stochastic optimization. International Conference on Learning Representations, arXiv:1412.6980. \url{https://doi.org/10.48550/arXiv.1412.6980}

\bibitem{paszke}
Paszke, A., Gross, S., Massa, F., Lerer, A., Bradbury, J., Chanan, G., Killeen, T., Lin, Z., Gimelshein, N., Antiga, L., Desmaison, A., K\"opf, A., Yang, E., DeVito, Z., Raison, M., Tejani, A., Chilamkurthy, S., Steiner, B., Fang, L., Bai, J., Chintala, S. (2019). PyTorch: An imperative style, high-performance deep learning library. \textit{Advances in Neural Information Processing Systems}, 32, arXiv:1912.01703. \url{https://doi.org/10.48550/arXiv.1912.01703}

\bibitem{angelopoulos2021}
Angelopoulos, A. N., Bates, S., Cand\`es, E. J., Jordan, M. I., Lei, L. (2021). Learn then test: Calibrating predictive algorithms to achieve risk control. \textit{arXiv preprint}, arXiv:2110.01052. \url{https://doi.org/10.48550/arXiv.2110.01052}

\bibitem{clopper}
Clopper, C. J., Pearson, E. S. (1934). The use of confidence or fiducial limits illustrated in the case of the binomial. \textit{Biometrika}, 26, 404--413. \url{https://doi.org/10.1093/biomet/26.4.404}

\bibitem{gundlach1998}
Gundlach, C. (1998). Pseudospectral apparent horizon finders: An efficient new algorithm. \textit{Physical Review D}, 57, 863--875. \url{https://doi.org/10.1103/PhysRevD.57.863}

\bibitem{jaramillo2011}
Jaramillo, G., Lousto, C. O. (2011). Study of multi black hole and ring singularity apparent horizons. \textit{Physical Review D}, 84, 104011. \url{https://doi.org/10.1103/PhysRevD.84.104011}

\end{thebibliography}
\end{document}